\documentclass[10pt,a4paper,twocolumn]{article}
\usepackage[british]{babel}
\usepackage[T1]{fontenc}
\usepackage{lmodern}
\usepackage{amsmath,amssymb}
\usepackage{graphicx}
\usepackage{booktabs}
\usepackage{longtable}
\usepackage{siunitx}
\usepackage[margin=18mm,columnsep=7mm]{geometry}
\usepackage[numbers,sort&compress]{natbib}
\usepackage{xcolor}
\usepackage{caption}
\usepackage{xurl}
\usepackage[colorlinks=true,linkcolor=blue!50!black,citecolor=blue!50!black]{hyperref}
\usepackage{cleveref}
\newcommand{\Rone}{\ensuremath{R_1}}
\newcommand{\Bone}{\ensuremath{B_1^+}}
\newcommand{\TR}{\ensuremath{T_\mathrm{R}}}
\newcommand{\TI}[1][]{\ensuremath{T_{\mathrm{I}\if\relax\detokenize{#1}\relax\else,#1\fi}}}

\newcommand{\TES}{\ensuremath{T_\mathrm{ES}}}
\newcommand{\TACQ}{\ensuremath{T_\mathrm{ACQ}}}
\newcommand{\runin}[1]{\textbf{\textit{#1}}}   %

\graphicspath{{figs/}}   %

\crefname{table}{Table}{Tables}
\crefname{figure}{Fig.}{Figs.}\Crefname{figure}{Fig.}{Figs.}
\crefname{equation}{Eq.}{Eqs.}\Crefname{equation}{Eq.}{Eqs.}\creflabelformat{equation}{(#2#1#3)}
\newcommand{\prot}[2]{#1\textsubscript{#2}}
\makeatletter
\newcommand{\atrset}[2]{\in@{--}{#2}%
  \ifin@\expandafter\gdef\csname atrkey@#1\endcsname{\ifmmode\mbox{#2}\else#2\fi}%
  \else\expandafter\gdef\csname atrkey@#1\endcsname{#2}\fi}
\makeatother
\newcommand{\atr}[1]{\ifcsname atrkey@#1\endcsname\csname atrkey@#1\endcsname\else\atrmissing{#1}\fi}
\newcommand{\atrmissing}[1]{\textcolor{red}{??\detokenize{#1}??}\PackageWarning{atr}{Undefined key #1}}
\atrset{acq/ses-1/fov}{230\times215.6\times172.8}
\atrset{acq/ses-1/grappa}{2}
\atrset{acq/ses-1/pf}{6/8}
\atrset{acq/ses-1/scantime}{11\,min 20\,s}
\atrset{acq/fatnav}{4}
\atrset{acq/channels}{32}
\atrset{acq/ses-2/fov}{230\times215.6\times153.6}
\atrset{acq/ses-2/grappa}{2}
\atrset{acq/ses-2/pf}{6/8}
\atrset{acq/ses-2/scantime}{20\,min 5\,s}
\atrset{boundary/count}{3}
\atrset{boundary/countword}{three}
\atrset{boundary/mixed/min}{31}
\atrset{boundary/mixed/max}{58}
\atrset{boundary/GM/min}{8}
\atrset{boundary/GM/max}{57}
\atrset{boundary/CSF/min}{6}
\atrset{boundary/CSF/max}{52}
\atrset{boundary/WM/max}{0.0}
\atrset{const/eta}{0.96}
\atrset{const/B1Variation/1}{0.9}
\atrset{const/B1Variation/2}{1.1}
\atrset{const/tissueThreshold}{0.9}
\atrset{const/csfStrictThreshold}{0.99}
\atrset{const/tissueRange/percentiles/1}{5}
\atrset{const/tissueRange/percentiles/2}{10}
\atrset{const/tissueRange/percentiles/3}{90}
\atrset{const/tissueRange/percentiles/4}{95}
\atrset{const/tissueRange/lower}{10}
\atrset{const/tissueRange/upper}{90}
\atrset{const/tissueRange/samplesPerSeries}{200000}
\atrset{const/uniBranchR1}{1}
\atrset{const/brainThreshold}{0.5}
\atrset{const/foldRange/1}{0.15}
\atrset{const/foldRange/2}{1.5}
\atrset{const/modelR1Range/1}{0.02}
\atrset{const/modelR1Range/2}{2}
\atrset{const/lutR1Range/1}{0.02}
\atrset{const/lutR1Range/2}{5}
\atrset{const/lutR1Step}{0.0001}
\atrset{const/headMask/factor}{4}
\atrset{const/headMask/percentile}{30}
\atrset{const/correctedLutR1Step}{0.0005}
\atrset{const/nlmWMCoreThreshold}{0.95}
\atrset{const/modelR1Step}{0.0001}
\atrset{const/nulling/binWidth}{0.001}
\atrset{const/nulling/histRange/1}{0}
\atrset{const/nulling/histRange/2}{2}
\atrset{const/nulling/window}{0.005}
\atrset{const/nulling/neighbourhood/1}{0.02}
\atrset{const/nulling/neighbourhood/2}{0.05}
\atrset{const/b1Sensitivity/R1GM}{0.7}
\atrset{const/b1Sensitivity/R1WM}{1.2}
\atrset{const/r1DiffThreshold}{0.05}
\atrset{const/recon/fatNavRes_mm}{4}
\atrset{const/sa2rage/B1Grid/1}{0.005}
\atrset{const/sa2rage/B1Grid/2}{0.005}
\atrset{const/sa2rage/B1Grid/3}{2.5}
\atrset{const/sa2rage/T1average}{1}
\atrset{const/b1Correction/R1Range/1}{0.02}
\atrset{const/b1Correction/R1Range/2}{5}
\atrset{const/b1Correction/R1Step}{0.0005}
\atrset{const/b1Correction/B1Grid/1}{0.4}
\atrset{const/b1Correction/B1Grid/2}{0.02}
\atrset{const/b1Correction/B1Grid/3}{1.6}
\atrset{const/b1Correction/validThreshold}{0.99}
\atrset{const/b1Correction/coregSep/1}{8}
\atrset{const/b1Correction/coregSep/2}{4}
\atrset{const/b1Correction/coregSep/3}{2}
\atrset{const/b1Correction/coregTol/1}{0.01}
\atrset{const/b1Correction/coregTol/2}{0.01}
\atrset{const/b1Correction/coregTol/3}{0.01}
\atrset{const/b1Correction/coregTol/4}{0.001}
\atrset{const/b1Correction/coregTol/5}{0.001}
\atrset{const/b1Correction/coregTol/6}{0.001}
\atrset{const/b1Correction/weightsUNIw2D/1}{100}
\atrset{const/b1Correction/weightsUNIw2D/2}{1}
\atrset{const/b1Correction/weightsDSRw2D/1}{1}
\atrset{const/b1Correction/weightsDSRw2D/2}{100}
\atrset{const/segmentation/clip/1}{0}
\atrset{const/segmentation/clip/2}{3}
\atrset{const/segmentation/biasReg}{10}
\atrset{const/segmentation/biasFwhm}{150}
\atrset{const/segmentation/nGauss/1}{1}
\atrset{const/segmentation/nGauss/2}{1}
\atrset{const/segmentation/nGauss/3}{2}
\atrset{const/segmentation/nGauss/4}{3}
\atrset{const/segmentation/nGauss/5}{4}
\atrset{const/segmentation/nGauss/6}{2}
\atrset{const/etaR1/R1Range/1}{0.02}
\atrset{const/etaR1/R1Range/2}{5}
\atrset{const/etaR1/R1Step}{0.0005}
\atrset{const/etaR1/etaGrid/1}{0.7}
\atrset{const/etaR1/etaGrid/2}{0.025}
\atrset{const/etaR1/etaGrid/3}{1}
\atrset{const/etaR1/B1Grid/1}{0.4}
\atrset{const/etaR1/B1Grid/2}{0.02}
\atrset{const/etaR1/B1Grid/3}{1.6}
\atrset{const/etaR1/weightsUNIw2D/1}{100}
\atrset{const/etaR1/weightsUNIw2D/2}{1}
\atrset{const/etaR1/weightsDSRw2D/1}{1}
\atrset{const/etaR1/weightsDSRw2D/2}{100}
\atrset{const/nlm/h}{0.15}
\atrset{const/nlm/searchRadius}{2}
\atrset{const/nlm/coreThreshold}{0.95}
\atrset{const/nlm/kappas/1}{0}
\atrset{const/nlm/kappas/2}{0.3}
\atrset{const/nlm/kappas/3}{0.4}
\atrset{const/nlm/kappas/4}{0.5}
\atrset{const/nlm/kappas/5}{0.6}
\atrset{const/nlm/kappas/6}{0.7}
\atrset{const/nlm/kappas/7}{0.8}
\atrset{const/nlm/kappas/8}{0.9}
\atrset{const/nlm/kappas/9}{1}
\atrset{const/pdFit/sigmaMm}{10}
\atrset{const/pdFit/iterations}{6}
\atrset{const/pdFit/minB1}{0.4}
\atrset{const/pdFit/minR1}{0.02}
\atrset{const/motion/sphereRadius}{80}
\atrset{const/boundary/halfWidth}{0.03}
\atrset{const/boundary/mixThreshold}{0.1}
\atrset{const/boundary/wmThreshold}{0.5}
\atrset{const/etaHist/binWidth}{0.005}
\atrset{const/etaHist/range/1}{0}
\atrset{const/etaHist/range/2}{2}
\atrset{const/etaRegions/etaGrid/1}{0.7}
\atrset{const/etaRegions/etaGrid/2}{0.001}
\atrset{const/etaRegions/etaGrid/3}{1}
\atrset{const/etaRegions/nMin/1}{300}
\atrset{const/etaRegions/nMin/2}{900}
\atrset{const/etaRegions/sdMargin}{0.002}
\atrset{const/etaB1Bins/range/1}{0.7}
\atrset{const/etaB1Bins/range/2}{1.2}
\atrset{const/etaB1Bins/width}{0.05}
\atrset{const/etaB1Bins/nMin}{2000}
\atrset{const/readoutMT/range/1}{0.74}
\atrset{const/readoutMT/range/2}{1.22}
\atrset{const/readoutMT/width}{0.04}
\atrset{const/readoutMT/nMin}{3000}
\atrset{const/etaScan/kGrid/1}{0.85}
\atrset{const/etaScan/kGrid/2}{0.025}
\atrset{const/etaScan/kGrid/3}{1.15}
\atrset{const/etaScan/etaGrid/1}{0.7}
\atrset{const/etaScan/etaGrid/2}{0.025}
\atrset{const/etaScan/etaGrid/3}{1}
\atrset{const/etaScan/B1Grid/1}{0.3}
\atrset{const/etaScan/B1Grid/2}{0.02}
\atrset{const/etaScan/B1Grid/3}{1.8}
\atrset{const/etaScan/R1Range/1}{0.02}
\atrset{const/etaScan/R1Range/2}{5}
\atrset{const/etaScan/R1Step}{0.0005}
\atrset{const/etaScan/nSample}{30000}
\atrset{const/etaScan/seed}{3}
\atrset{const/etaScan/csfThreshold}{0.95}
\atrset{const/etaScan/csfMaxR1}{0.4}
\atrset{const/etaTissue/B1Grid/1}{0.4}
\atrset{const/etaTissue/B1Grid/2}{0.02}
\atrset{const/etaTissue/B1Grid/3}{1.6}
\atrset{const/etaTissue/etaGrid/1}{0.7}
\atrset{const/etaTissue/etaGrid/2}{0.025}
\atrset{const/etaTissue/etaGrid/3}{1}
\atrset{const/etaTissue/R1Range/1}{0.02}
\atrset{const/etaTissue/R1Range/2}{5}
\atrset{const/etaTissue/R1Step}{0.0005}
\atrset{const/etaSweep/etaGrid/1}{0.7}
\atrset{const/etaSweep/etaGrid/2}{0.02}
\atrset{const/etaSweep/etaGrid/3}{1}
\atrset{const/etaSweep/B1Grid/1}{0.4}
\atrset{const/etaSweep/B1Grid/2}{0.02}
\atrset{const/etaSweep/B1Grid/3}{1.6}
\atrset{const/etaSweep/R1Range/1}{0.02}
\atrset{const/etaSweep/R1Range/2}{5}
\atrset{const/etaSweep/R1Step}{0.0005}
\atrset{const/etaVsB1/etaGrid/1}{0.7}
\atrset{const/etaVsB1/etaGrid/2}{0.0125}
\atrset{const/etaVsB1/etaGrid/3}{1}
\atrset{const/etaVsB1/B1Grid/1}{0.4}
\atrset{const/etaVsB1/B1Grid/2}{0.02}
\atrset{const/etaVsB1/B1Grid/3}{1.6}
\atrset{const/etaVsB1/binEdges/1}{0.7}
\atrset{const/etaVsB1/binEdges/2}{0.04}
\atrset{const/etaVsB1/binEdges/3}{1.26}
\atrset{const/etaVsB1/R1Range/1}{0.02}
\atrset{const/etaVsB1/R1Range/2}{5}
\atrset{const/etaVsB1/R1Step}{0.0005}
\atrset{const/etaVsB1/nSample}{15000}
\atrset{const/etaVsB1/nMin}{500}
\atrset{const/etaVsB1/seed}{3}
\atrset{const/etaRegionScan/etaGrid/1}{0.7}
\atrset{const/etaRegionScan/etaGrid/2}{0.02}
\atrset{const/etaRegionScan/etaGrid/3}{1}
\atrset{const/etaRegionScan/B1Grid/1}{0.4}
\atrset{const/etaRegionScan/B1Grid/2}{0.02}
\atrset{const/etaRegionScan/B1Grid/3}{1.6}
\atrset{const/etaRegionScan/R1Range/1}{0.02}
\atrset{const/etaRegionScan/R1Range/2}{5}
\atrset{const/etaRegionScan/R1Step}{0.0005}
\atrset{const/etaRegionScan/coregSep/1}{4}
\atrset{const/etaRegionScan/coregSep/2}{2}
\atrset{const/etaMap/etaGrid/1}{0.7}
\atrset{const/etaMap/etaGrid/2}{0.025}
\atrset{const/etaMap/etaGrid/3}{1}
\atrset{const/etaMap/B1Grid/1}{0.4}
\atrset{const/etaMap/B1Grid/2}{0.04}
\atrset{const/etaMap/B1Grid/3}{1.6}
\atrset{const/etaMap/R1Range/1}{0.02}
\atrset{const/etaMap/R1Range/2}{5}
\atrset{const/etaMap/R1Step}{0.0005}
\atrset{const/etaMap/coregSep/1}{4}
\atrset{const/etaMap/coregSep/2}{2}
\atrset{const/etaNucleiScan/kGrid/1}{0.85}
\atrset{const/etaNucleiScan/kGrid/2}{0.025}
\atrset{const/etaNucleiScan/kGrid/3}{1.15}
\atrset{const/etaNucleiScan/etaGrid/1}{0.7}
\atrset{const/etaNucleiScan/etaGrid/2}{0.01}
\atrset{const/etaNucleiScan/etaGrid/3}{1}
\atrset{const/etaNucleiScan/B1Grid/1}{0.3}
\atrset{const/etaNucleiScan/B1Grid/2}{0.02}
\atrset{const/etaNucleiScan/B1Grid/3}{1.8}
\atrset{const/etaNucleiScan/R1Range/1}{0.02}
\atrset{const/etaNucleiScan/R1Range/2}{5}
\atrset{const/etaNucleiScan/R1Step}{0.0005}
\atrset{const/etaNucleiScan/nSample}{20000}
\atrset{const/etaNucleiScan/seed}{5}
\atrset{const/slabProfile/kGrid/1}{0.5}
\atrset{const/slabProfile/kGrid/2}{0.01}
\atrset{const/slabProfile/kGrid/3}{1.25}
\atrset{const/slabProfile/uEdges/1}{-0.5}
\atrset{const/slabProfile/uEdges/2}{0.05}
\atrset{const/slabProfile/uEdges/3}{0.5}
\atrset{const/slabProfile/B1Grid/1}{0.3}
\atrset{const/slabProfile/B1Grid/2}{0.02}
\atrset{const/slabProfile/B1Grid/3}{1.8}
\atrset{const/slabProfile/R1Range/1}{0.02}
\atrset{const/slabProfile/R1Range/2}{5}
\atrset{const/slabProfile/R1Step}{0.0005}
\atrset{const/slabProfile/nSample}{15000}
\atrset{const/slabProfile/nMin}{500}
\atrset{const/slabProfile/seed}{4}
\atrset{const/slabProfile/uLimit}{0.2}
\atrset{const/lutWeights/uniWeighted/1}{100}
\atrset{const/lutWeights/uniWeighted/2}{1}
\atrset{const/lutWeights/dsrWeighted/1}{1}
\atrset{const/lutWeights/dsrWeighted/2}{100}
\atrset{eta/span/WM/M0/min}{0.114}
\atrset{eta/span/WM/M0/max}{0.123}
\atrset{eta/span/WM/M0/range}{0.114--0.123}
\atrset{eta/span/WM/M0/max2}{0.12}
\atrset{eta/span/WM/MB/min}{0.133}
\atrset{eta/span/WM/MB/max}{0.140}
\atrset{eta/span/WM/MB/range}{0.133--0.140}
\atrset{eta/span/WM/MB/max2}{0.14}
\atrset{eta/sd/ses1_0p9/GM/M0/min}{0.020}
\atrset{eta/sd/ses1_0p9/GM/M0/max}{0.022}
\atrset{eta/sd/ses1_0p9/GM/M0/range}{0.020--0.022}
\atrset{eta/sd/ses1_0p9/GM/M0/mean}{0.021}
\atrset{eta/sd/ses1_0p9/WM/M0/min}{0.045}
\atrset{eta/sd/ses1_0p9/WM/M0/max}{0.047}
\atrset{eta/sd/ses1_0p9/WM/M0/range}{0.045--0.047}
\atrset{eta/sd/ses1_0p9/WM/M0/mean}{0.046}
\atrset{eta/sd/ses1_0p9/CSF/M0/min}{0.012}
\atrset{eta/sd/ses1_0p9/CSF/M0/max}{0.015}
\atrset{eta/sd/ses1_0p9/CSF/M0/range}{0.012--0.015}
\atrset{eta/sd/ses1_0p9/CSF/M0/mean}{0.014}
\atrset{eta/sd/ses1_0p9/GM/MB/min}{0.026}
\atrset{eta/sd/ses1_0p9/GM/MB/max}{0.028}
\atrset{eta/sd/ses1_0p9/GM/MB/range}{0.026--0.028}
\atrset{eta/sd/ses1_0p9/GM/MB/mean}{0.027}
\atrset{eta/sd/ses1_0p9/WM/MB/min}{0.048}
\atrset{eta/sd/ses1_0p9/WM/MB/max}{0.052}
\atrset{eta/sd/ses1_0p9/WM/MB/range}{0.048--0.052}
\atrset{eta/sd/ses1_0p9/WM/MB/mean}{0.050}
\atrset{eta/sd/ses1_0p9/CSF/MB/min}{0.005}
\atrset{eta/sd/ses1_0p9/CSF/MB/max}{0.012}
\atrset{eta/sd/ses1_0p9/CSF/MB/range}{0.005--0.012}
\atrset{eta/sd/ses1_0p9/CSF/MB/mean}{0.009}
\atrset{eta/sd/ses1_0p9/GM/MT/min}{0.003}
\atrset{eta/sd/ses1_0p9/GM/MT/max}{0.007}
\atrset{eta/sd/ses1_0p9/GM/MT/range}{0.003--0.007}
\atrset{eta/sd/ses1_0p9/GM/MT/mean}{0.005}
\atrset{eta/sd/ses1_0p9/WM/MT/min}{0.006}
\atrset{eta/sd/ses1_0p9/WM/MT/max}{0.007}
\atrset{eta/sd/ses1_0p9/WM/MT/range}{0.006--0.007}
\atrset{eta/sd/ses1_0p9/WM/MT/mean}{0.006}
\atrset{eta/sd/ses1_0p9/CSF/MT/min}{0.003}
\atrset{eta/sd/ses1_0p9/CSF/MT/max}{0.012}
\atrset{eta/sd/ses1_0p9/CSF/MT/range}{0.003--0.012}
\atrset{eta/sd/ses1_0p9/CSF/MT/mean}{0.008}
\atrset{eta/sd/ses1_0p9/GM/ME/min}{0.002}
\atrset{eta/sd/ses1_0p9/GM/ME/max}{0.006}
\atrset{eta/sd/ses1_0p9/GM/ME/range}{0.002--0.006}
\atrset{eta/sd/ses1_0p9/GM/ME/mean}{0.005}
\atrset{eta/sd/ses1_0p9/WM/ME/min}{0.005}
\atrset{eta/sd/ses1_0p9/WM/ME/max}{0.006}
\atrset{eta/sd/ses1_0p9/WM/ME/range}{0.005--0.006}
\atrset{eta/sd/ses1_0p9/WM/ME/mean}{0.005}
\atrset{eta/sd/ses1_0p9/CSF/ME/min}{0.004}
\atrset{eta/sd/ses1_0p9/CSF/ME/max}{0.011}
\atrset{eta/sd/ses1_0p9/CSF/ME/range}{0.004--0.011}
\atrset{eta/sd/ses1_0p9/CSF/ME/mean}{0.008}
\atrset{eta/sd/ses2_0p6/GM/M0/min}{0.008}
\atrset{eta/sd/ses2_0p6/GM/M0/max}{0.013}
\atrset{eta/sd/ses2_0p6/GM/M0/range}{0.008--0.013}
\atrset{eta/sd/ses2_0p6/GM/M0/mean}{0.011}
\atrset{eta/sd/ses2_0p6/WM/M0/min}{0.037}
\atrset{eta/sd/ses2_0p6/WM/M0/max}{0.038}
\atrset{eta/sd/ses2_0p6/WM/M0/range}{0.037--0.038}
\atrset{eta/sd/ses2_0p6/WM/M0/mean}{0.038}
\atrset{eta/sd/ses2_0p6/CSF/M0/min}{0.010}
\atrset{eta/sd/ses2_0p6/CSF/M0/max}{0.017}
\atrset{eta/sd/ses2_0p6/CSF/M0/range}{0.010--0.017}
\atrset{eta/sd/ses2_0p6/CSF/M0/mean}{0.013}
\atrset{eta/sd/ses2_0p6/GM/MB/min}{0.027}
\atrset{eta/sd/ses2_0p6/GM/MB/max}{0.029}
\atrset{eta/sd/ses2_0p6/GM/MB/range}{0.027--0.029}
\atrset{eta/sd/ses2_0p6/GM/MB/mean}{0.028}
\atrset{eta/sd/ses2_0p6/WM/MB/min}{0.049}
\atrset{eta/sd/ses2_0p6/WM/MB/max}{0.054}
\atrset{eta/sd/ses2_0p6/WM/MB/range}{0.049--0.054}
\atrset{eta/sd/ses2_0p6/WM/MB/mean}{0.052}
\atrset{eta/sd/ses2_0p6/CSF/MB/min}{0.010}
\atrset{eta/sd/ses2_0p6/CSF/MB/max}{0.028}
\atrset{eta/sd/ses2_0p6/CSF/MB/range}{0.010--0.028}
\atrset{eta/sd/ses2_0p6/CSF/MB/mean}{0.019}
\atrset{eta/sd/ses2_0p6/GM/ME/min}{0.012}
\atrset{eta/sd/ses2_0p6/GM/ME/max}{0.016}
\atrset{eta/sd/ses2_0p6/GM/ME/range}{0.012--0.016}
\atrset{eta/sd/ses2_0p6/GM/ME/mean}{0.015}
\atrset{eta/sd/ses2_0p6/WM/ME/min}{0.013}
\atrset{eta/sd/ses2_0p6/WM/ME/max}{0.015}
\atrset{eta/sd/ses2_0p6/WM/ME/range}{0.013--0.015}
\atrset{eta/sd/ses2_0p6/WM/ME/mean}{0.014}
\atrset{eta/sd/ses2_0p6/CSF/ME/min}{0.010}
\atrset{eta/sd/ses2_0p6/CSF/ME/max}{0.024}
\atrset{eta/sd/ses2_0p6/CSF/ME/range}{0.010--0.024}
\atrset{eta/sd/ses2_0p6/CSF/ME/mean}{0.018}
\atrset{eta/sd/ses2_0p6/GM/M0_NLM/min}{0.008}
\atrset{eta/sd/ses2_0p6/GM/M0_NLM/max}{0.013}
\atrset{eta/sd/ses2_0p6/GM/M0_NLM/range}{0.008--0.013}
\atrset{eta/sd/ses2_0p6/GM/M0_NLM/mean}{0.011}
\atrset{eta/sd/ses2_0p6/WM/M0_NLM/min}{0.037}
\atrset{eta/sd/ses2_0p6/WM/M0_NLM/max}{0.039}
\atrset{eta/sd/ses2_0p6/WM/M0_NLM/range}{0.037--0.039}
\atrset{eta/sd/ses2_0p6/WM/M0_NLM/mean}{0.038}
\atrset{eta/sd/ses2_0p6/CSF/M0_NLM/min}{0.009}
\atrset{eta/sd/ses2_0p6/CSF/M0_NLM/max}{0.017}
\atrset{eta/sd/ses2_0p6/CSF/M0_NLM/range}{0.009--0.017}
\atrset{eta/sd/ses2_0p6/CSF/M0_NLM/mean}{0.012}
\atrset{eta/sd/ses2_0p6/GM/MB_NLM/min}{0.025}
\atrset{eta/sd/ses2_0p6/GM/MB_NLM/max}{0.026}
\atrset{eta/sd/ses2_0p6/GM/MB_NLM/range}{0.025--0.026}
\atrset{eta/sd/ses2_0p6/GM/MB_NLM/mean}{0.026}
\atrset{eta/sd/ses2_0p6/WM/MB_NLM/min}{0.049}
\atrset{eta/sd/ses2_0p6/WM/MB_NLM/max}{0.054}
\atrset{eta/sd/ses2_0p6/WM/MB_NLM/range}{0.049--0.054}
\atrset{eta/sd/ses2_0p6/WM/MB_NLM/mean}{0.051}
\atrset{eta/sd/ses2_0p6/CSF/MB_NLM/min}{0.012}
\atrset{eta/sd/ses2_0p6/CSF/MB_NLM/max}{0.028}
\atrset{eta/sd/ses2_0p6/CSF/MB_NLM/range}{0.012--0.028}
\atrset{eta/sd/ses2_0p6/CSF/MB_NLM/mean}{0.020}
\atrset{eta/sd/ses2_0p6/GM/ME_NLM/min}{0.010}
\atrset{eta/sd/ses2_0p6/GM/ME_NLM/max}{0.014}
\atrset{eta/sd/ses2_0p6/GM/ME_NLM/range}{0.010--0.014}
\atrset{eta/sd/ses2_0p6/GM/ME_NLM/mean}{0.012}
\atrset{eta/sd/ses2_0p6/WM/ME_NLM/min}{0.009}
\atrset{eta/sd/ses2_0p6/WM/ME_NLM/max}{0.011}
\atrset{eta/sd/ses2_0p6/WM/ME_NLM/range}{0.009--0.011}
\atrset{eta/sd/ses2_0p6/WM/ME_NLM/mean}{0.011}
\atrset{eta/sd/ses2_0p6/CSF/ME_NLM/min}{0.011}
\atrset{eta/sd/ses2_0p6/CSF/ME_NLM/max}{0.025}
\atrset{eta/sd/ses2_0p6/CSF/ME_NLM/range}{0.011--0.025}
\atrset{eta/sd/ses2_0p6/CSF/ME_NLM/mean}{0.018}
\atrset{eta/sd/ses2_all/GM/M0/min}{0.012}
\atrset{eta/sd/ses2_all/GM/M0/max}{0.016}
\atrset{eta/sd/ses2_all/GM/M0/range}{0.012--0.016}
\atrset{eta/sd/ses2_all/GM/M0/mean}{0.014}
\atrset{eta/sd/ses2_all/WM/M0/min}{0.043}
\atrset{eta/sd/ses2_all/WM/M0/max}{0.050}
\atrset{eta/sd/ses2_all/WM/M0/range}{0.043--0.050}
\atrset{eta/sd/ses2_all/WM/M0/mean}{0.047}
\atrset{eta/sd/ses2_all/CSF/M0/min}{0.008}
\atrset{eta/sd/ses2_all/CSF/M0/max}{0.018}
\atrset{eta/sd/ses2_all/CSF/M0/range}{0.008--0.018}
\atrset{eta/sd/ses2_all/CSF/M0/mean}{0.013}
\atrset{eta/sd/ses2_all/GM/MB/min}{0.023}
\atrset{eta/sd/ses2_all/GM/MB/max}{0.024}
\atrset{eta/sd/ses2_all/GM/MB/range}{0.023--0.024}
\atrset{eta/sd/ses2_all/GM/MB/mean}{0.023}
\atrset{eta/sd/ses2_all/WM/MB/min}{0.047}
\atrset{eta/sd/ses2_all/WM/MB/max}{0.055}
\atrset{eta/sd/ses2_all/WM/MB/range}{0.047--0.055}
\atrset{eta/sd/ses2_all/WM/MB/mean}{0.052}
\atrset{eta/sd/ses2_all/CSF/MB/min}{0.009}
\atrset{eta/sd/ses2_all/CSF/MB/max}{0.026}
\atrset{eta/sd/ses2_all/CSF/MB/range}{0.009--0.026}
\atrset{eta/sd/ses2_all/CSF/MB/mean}{0.020}
\atrset{eta/sd/ses2_all/GM/ME/min}{0.010}
\atrset{eta/sd/ses2_all/GM/ME/max}{0.014}
\atrset{eta/sd/ses2_all/GM/ME/range}{0.010--0.014}
\atrset{eta/sd/ses2_all/GM/ME/mean}{0.012}
\atrset{eta/sd/ses2_all/WM/ME/min}{0.011}
\atrset{eta/sd/ses2_all/WM/ME/max}{0.013}
\atrset{eta/sd/ses2_all/WM/ME/range}{0.011--0.013}
\atrset{eta/sd/ses2_all/WM/ME/mean}{0.012}
\atrset{eta/sd/ses2_all/CSF/ME/min}{0.009}
\atrset{eta/sd/ses2_all/CSF/ME/max}{0.023}
\atrset{eta/sd/ses2_all/CSF/ME/range}{0.009--0.023}
\atrset{eta/sd/ses2_all/CSF/ME/mean}{0.018}
\atrset{eta/fold/MB_ME/WM/min}{8.5}
\atrset{eta/fold/MB_ME/WM/max}{11.4}
\atrset{eta/fold/MB_ME/WM/range}{8.5--11.4}
\atrset{eta/fold/MB_ME/GM/min}{4.2}
\atrset{eta/fold/MB_ME/GM/max}{11.6}
\atrset{eta/fold/MB_ME/GM/range}{4.2--11.6}
\atrset{eta/fold/M0_ME/WM/min}{8}
\atrset{eta/fold/M0_ME/WM/max}{10}
\atrset{eta/fold/M0_ME/WM/range}{8--10}
\atrset{eta/tissue/GM/min}{0.88}
\atrset{eta/tissue/GM/max}{0.88}
\atrset{eta/tissue/GM/range}{0.88}
\atrset{eta/tissue/GM/mean}{0.88}
\atrset{eta/tissue/GM/s1}{0.883}
\atrset{eta/tissue/GM/s2}{0.876}
\atrset{eta/tissue/GM/s3}{0.877}
\atrset{eta/tissue/GM/R1/min}{0.64}
\atrset{eta/tissue/GM/R1/max}{0.70}
\atrset{eta/tissue/GM/R1/range}{0.64--0.70}
\atrset{eta/tissue/WM/min}{0.81}
\atrset{eta/tissue/WM/max}{0.81}
\atrset{eta/tissue/WM/range}{0.81}
\atrset{eta/tissue/WM/mean}{0.81}
\atrset{eta/tissue/WM/s1}{0.814}
\atrset{eta/tissue/WM/s2}{0.805}
\atrset{eta/tissue/WM/s3}{0.810}
\atrset{eta/tissue/WM/R1/min}{1.02}
\atrset{eta/tissue/WM/R1/max}{1.09}
\atrset{eta/tissue/WM/R1/range}{1.02--1.09}
\atrset{eta/tissue/CSF/min}{0.96}
\atrset{eta/tissue/CSF/max}{0.98}
\atrset{eta/tissue/CSF/range}{0.96--0.98}
\atrset{eta/tissue/CSF/mean}{0.97}
\atrset{eta/tissue/CSF/s1}{0.958}
\atrset{eta/tissue/CSF/s2}{0.980}
\atrset{eta/tissue/CSF/s3}{0.983}
\atrset{eta/tissue/CSF/R1/min}{0.25}
\atrset{eta/tissue/CSF/R1/max}{0.25}
\atrset{eta/tissue/CSF/R1/range}{0.25}
\atrset{eta/line/a}{1.020}
\atrset{eta/line/negb}{0.202}
\atrset{eta/line/rms}{0.009}
\atrset{eta/line/maxres/CSF}{0.013}
\atrset{eta/line/own/s1}{-0.188}
\atrset{eta/line/loso/s1/a}{1.029}
\atrset{eta/line/loso/s1/negb}{0.209}
\atrset{eta/line/own/s2}{-0.212}
\atrset{eta/line/loso/s2/a}{1.017}
\atrset{eta/line/loso/s2/negb}{0.197}
\atrset{eta/line/own/s3}{-0.207}
\atrset{eta/line/loso/s3/a}{1.016}
\atrset{eta/line/loso/s3/negb}{0.200}
\atrset{eta/line/loso/da}{0.008}
\atrset{eta/line/loso/db}{0.007}
\atrset{eta/line/seg/CSFGM}{-0.229}
\atrset{eta/line/seg/GMWM}{-0.174}
\atrset{eta/line/atb0}{0.966}
\atrset{eta/kscan/ses1/sdgain/max}{0.004}
\atrset{eta/kscan/ses1/k/min}{1.000}
\atrset{eta/kscan/ses1/k/max}{1.050}
\atrset{eta/kscan/ses1/k/range}{1.000--1.050}
\atrset{eta/kscan/ses1/k2/min}{1.00}
\atrset{eta/kscan/ses1/k2/max}{1.05}
\atrset{eta/kscan/ses1/k2/range}{1.00--1.05}
\atrset{eta/kscan/ses1/kdevmax}{5}
\atrset{eta/kscan/ses1/etaGM/min}{0.875}
\atrset{eta/kscan/ses1/etaGM/max}{0.900}
\atrset{eta/kscan/ses1/etaGM/range}{0.875--0.900}
\atrset{eta/kscan/ses1/etaWM/min}{0.800}
\atrset{eta/kscan/ses1/etaWM/max}{0.825}
\atrset{eta/kscan/ses1/etaWM/range}{0.800--0.825}
\atrset{eta/kscan/ses1/sdGM/min}{0.003}
\atrset{eta/kscan/ses1/sdGM/max}{0.003}
\atrset{eta/kscan/ses1/sdGM/range}{0.003}
\atrset{eta/kscan/ses1/sdWM/min}{0.004}
\atrset{eta/kscan/ses1/sdWM/max}{0.007}
\atrset{eta/kscan/ses1/sdWM/range}{0.004--0.007}
\atrset{eta/kscan/ses2/sdgain/max}{0.014}
\atrset{eta/kscan/ses2/k/min}{1.050}
\atrset{eta/kscan/ses2/k/max}{1.075}
\atrset{eta/kscan/ses2/k/range}{1.050--1.075}
\atrset{eta/kscan/ses2/k2/min}{1.05}
\atrset{eta/kscan/ses2/k2/max}{1.08}
\atrset{eta/kscan/ses2/k2/range}{1.05--1.08}
\atrset{eta/kscan/ses2/kdevmax}{7}
\atrset{eta/kscan/ses2/etaGM/min}{0.875}
\atrset{eta/kscan/ses2/etaGM/max}{0.900}
\atrset{eta/kscan/ses2/etaGM/range}{0.875--0.900}
\atrset{eta/kscan/ses2/etaWM/min}{0.800}
\atrset{eta/kscan/ses2/etaWM/max}{0.825}
\atrset{eta/kscan/ses2/etaWM/range}{0.800--0.825}
\atrset{eta/kscan/ses2/sdGM/min}{0.003}
\atrset{eta/kscan/ses2/sdGM/max}{0.005}
\atrset{eta/kscan/ses2/sdGM/range}{0.003--0.005}
\atrset{eta/kscan/ses2/sdWM/min}{0.002}
\atrset{eta/kscan/ses2/sdWM/max}{0.005}
\atrset{eta/kscan/ses2/sdWM/range}{0.002--0.005}
\atrset{eta/kscan/ses2/fixed/k100/GM/min}{0.015}
\atrset{eta/kscan/ses2/fixed/k100/GM/max}{0.019}
\atrset{eta/kscan/ses2/fixed/k100/GM/range}{0.015--0.019}
\atrset{eta/kscan/ses2/fixed/k100/WM/min}{0.015}
\atrset{eta/kscan/ses2/fixed/k100/WM/max}{0.016}
\atrset{eta/kscan/ses2/fixed/k100/WM/range}{0.015--0.016}
\atrset{eta/kscan/ses2/fixed/k105/GM/min}{0.003}
\atrset{eta/kscan/ses2/fixed/k105/GM/max}{0.008}
\atrset{eta/kscan/ses2/fixed/k105/GM/range}{0.003--0.008}
\atrset{eta/kscan/ses2/fixed/k105/WM/min}{0.004}
\atrset{eta/kscan/ses2/fixed/k105/WM/max}{0.007}
\atrset{eta/kscan/ses2/fixed/k105/WM/range}{0.004--0.007}
\atrset{eta/vsb1/GM/eta/min}{0.861}
\atrset{eta/vsb1/GM/eta/max}{0.891}
\atrset{eta/vsb1/GM/eta/range}{0.861--0.891}
\atrset{eta/vsb1/GM/b1/min}{0.74}
\atrset{eta/vsb1/GM/b1/max}{1.16}
\atrset{eta/vsb1/GM/b1/range}{0.74--1.16}
\atrset{eta/vsb1/WM/eta/min}{0.800}
\atrset{eta/vsb1/WM/eta/max}{0.822}
\atrset{eta/vsb1/WM/eta/range}{0.800--0.822}
\atrset{eta/vsb1/WM/b1/min}{0.78}
\atrset{eta/vsb1/WM/b1/max}{1.13}
\atrset{eta/vsb1/WM/b1/range}{0.78--1.13}
\atrset{eta/vsb1/CSF/eta/min}{0.934}
\atrset{eta/vsb1/CSF/eta/max}{0.994}
\atrset{eta/vsb1/CSF/eta/range}{0.934--0.994}
\atrset{eta/vsb1/CSF/b1/min}{0.76}
\atrset{eta/vsb1/CSF/b1/max}{1.17}
\atrset{eta/vsb1/CSF/b1/range}{0.76--1.17}
\atrset{eta/vsb1/b1span}{42}
\atrset{eta/pulse/diff/min}{-0.001}
\atrset{eta/pulse/diff/max}{+0.002}
\atrset{eta/pulse/diff/range}{-0.001--+0.002}
\atrset{eta/pulse/csflower/min}{0.002}
\atrset{eta/pulse/csflower/max}{0.007}
\atrset{eta/pulse/csflower/range}{0.002--0.007}
\atrset{eta/sweep/GM/eta}{0.880}
\atrset{eta/sweep/GM/sd}{0.006}
\atrset{eta/sweep/WM/eta}{0.800}
\atrset{eta/sweep/WM/sd}{0.006}
\atrset{eta/sweep/GM/etafit}{0.875}
\atrset{eta/sweep/GM/sdfit}{0.006}
\atrset{eta/sweep/WM/etafit}{0.804}
\atrset{eta/sweep/WM/sdfit}{0.006}
\atrset{eta/sweep/all/GM/etafit/min}{0.87}
\atrset{eta/sweep/all/GM/etafit/max}{0.88}
\atrset{eta/sweep/all/GM/etafit/range}{0.87--0.88}
\atrset{eta/sweep/all/WM/etafit/min}{0.80}
\atrset{eta/sweep/all/WM/etafit/max}{0.81}
\atrset{eta/sweep/all/WM/etafit/range}{0.80--0.81}
\atrset{eta/sweep/cross/eta}{0.84}
\atrset{eta/sweep/cross/sd}{0.013}
\atrset{eta/sweep/cross/fold/min}{2.2}
\atrset{eta/sweep/cross/fold/max}{2.2}
\atrset{eta/sweep/cross/fold/range}{2.2}
\atrset{eta/sweep/at096/GM}{0.028}
\atrset{eta/sweep/at096/WM}{0.052}
\atrset{eta/deta/A900/GM}{0.63}
\atrset{eta/deta/A900/WM}{0.62}
\atrset{eta/deta/B900/GM}{0.85}
\atrset{eta/deta/B900/WM}{1.09}
\atrset{eta/deta/C900/GM}{0.90}
\atrset{eta/deta/C900/WM}{1.25}
\atrset{eta/deta/D900/GM}{0.87}
\atrset{eta/deta/D900/WM}{0.95}
\atrset{eta/deta/E900/GM}{1.49}
\atrset{eta/deta/E900/WM}{1.52}
\atrset{eta/deta/C600/GM}{0.79}
\atrset{eta/deta/C600/WM}{1.00}
\atrset{eta/deta/A600/GM}{0.53}
\atrset{eta/deta/A600/WM}{0.49}
\atrset{eta/deta/B600/GM}{0.95}
\atrset{eta/deta/B600/WM}{0.93}
\atrset{eta/deta/ratio/WM}{2.4}
\atrset{eta/map/csf/low/min}{0.87}
\atrset{eta/map/csf/low/max}{0.87}
\atrset{eta/map/csf/low/range}{0.87}
\atrset{eta/map/csf/high/min}{0.90}
\atrset{eta/map/csf/high/max}{0.93}
\atrset{eta/map/csf/high/range}{0.90--0.93}
\atrset{eta/map/median/GM/min}{0.871}
\atrset{eta/map/median/GM/max}{0.880}
\atrset{eta/map/median/GM/range}{0.871--0.880}
\atrset{eta/map/median/WM/min}{0.831}
\atrset{eta/map/median/WM/max}{0.841}
\atrset{eta/map/median/WM/range}{0.831--0.841}
\atrset{eta/loo/rms/GM/m0}{0.030}
\atrset{eta/loo/rms/GM/m1}{0.015}
\atrset{eta/loo/rms/GM/m2}{0.008}
\atrset{eta/loo/rms/WM/m0}{0.056}
\atrset{eta/loo/rms/WM/m1}{0.014}
\atrset{eta/loo/rms/WM/m2}{0.011}
\atrset{eta/loo/rms/CSF/m0}{0.007}
\atrset{eta/loo/rms/CSF/m1}{0.037}
\atrset{eta/loo/rms/CSF/m2}{0.016}
\atrset{eta/loo/A900/WM/m0}{-0.08}
\atrset{eta/loo/A900/WM/m2/min}{+0.007}
\atrset{eta/loo/A900/WM/m2/max}{+0.012}
\atrset{eta/loo/A900/WM/m2/range}{+0.007--+0.012}
\atrset{eta/loo/E900/WM/m0}{+0.09}
\atrset{eta/loo/E900/WM/m2/min}{+0.017}
\atrset{eta/loo/E900/WM/m2/max}{+0.021}
\atrset{eta/loo/E900/WM/m2/range}{+0.017--+0.021}
\atrset{eta/loo/E900/WM/m2abs/min}{0.017}
\atrset{eta/loo/E900/WM/m2abs/max}{0.021}
\atrset{eta/loo/E900/WM/m2abs/range}{0.017--0.021}
\atrset{eta/loo/E900/WM/m0abs}{0.09}
\atrset{eta/loo/E900/CSF/m1/min}{-0.08}
\atrset{eta/loo/E900/CSF/m1/max}{-0.06}
\atrset{eta/loo/E900/CSF/m1/range}{-0.08---0.06}
\atrset{eta/loo/s1/E900/CSF/eta}{0.86}
\atrset{eta/loso/GM/own/min}{0.0028}
\atrset{eta/loso/GM/own/max}{0.0069}
\atrset{eta/loso/GM/own/range}{0.0028--0.0069}
\atrset{eta/loso/GM/others/min}{0.0029}
\atrset{eta/loso/GM/others/max}{0.0072}
\atrset{eta/loso/GM/others/range}{0.0029--0.0072}
\atrset{eta/loso/GM/increase/min}{0.000}
\atrset{eta/loso/GM/increase/max}{0.000}
\atrset{eta/loso/GM/increase/range}{0.000}
\atrset{eta/loso/GM/increase/max4}{0.0003}
\atrset{eta/loso/WM/own/min}{0.0058}
\atrset{eta/loso/WM/own/max}{0.0072}
\atrset{eta/loso/WM/own/range}{0.0058--0.0072}
\atrset{eta/loso/WM/others/min}{0.0059}
\atrset{eta/loso/WM/others/max}{0.0077}
\atrset{eta/loso/WM/others/range}{0.0059--0.0077}
\atrset{eta/loso/WM/increase/min}{0.000}
\atrset{eta/loso/WM/increase/max}{0.001}
\atrset{eta/loso/WM/increase/range}{0.000--0.001}
\atrset{eta/loso/WM/increase/max4}{0.0005}
\atrset{eta/loso/CSF/own/min}{0.0020}
\atrset{eta/loso/CSF/own/max}{0.0063}
\atrset{eta/loso/CSF/own/range}{0.0020--0.0063}
\atrset{eta/loso/CSF/others/min}{0.0035}
\atrset{eta/loso/CSF/others/max}{0.0089}
\atrset{eta/loso/CSF/others/range}{0.0035--0.0089}
\atrset{eta/loso/CSF/increase/min}{0.001}
\atrset{eta/loso/CSF/increase/max}{0.003}
\atrset{eta/loso/CSF/increase/range}{0.001--0.003}
\atrset{eta/loso/CSF/increase/max4}{0.0026}
\atrset{eta/loso/GMWM/increase/max}{0.0005}
\atrset{eta/ses2/CA/WM/s1}{0.002}
\atrset{eta/ses2/CA/WM/s2}{0.008}
\atrset{eta/ses2/CA/WM/s3}{0.003}
\atrset{eta/ses2/CA/WM/max}{0.008}
\atrset{eta/ses2/C900vsCA/max}{0.005}
\atrset{eta/ses2/B600offset/min}{0.021}
\atrset{eta/ses2/B600offset/max}{0.025}
\atrset{eta/ses2/B600offset/range}{0.021--0.025}
\atrset{eta/ses2/AminusC/GM/min}{0.007}
\atrset{eta/ses2/AminusC/GM/max}{0.014}
\atrset{eta/ses2/AminusC/GM/range}{0.007--0.014}
\atrset{eta/ses2/C900sessions/GM/min}{0.001}
\atrset{eta/ses2/C900sessions/GM/max}{0.007}
\atrset{eta/ses2/C900sessions/GM/range}{0.001--0.007}
\atrset{eta/ses2/C900sessions/WM/min}{0.001}
\atrset{eta/ses2/C900sessions/WM/max}{0.010}
\atrset{eta/ses2/C900sessions/WM/range}{0.001--0.010}
\atrset{eta/ses2/C900sessions/max}{0.010}
\atrset{eta/ses2/B600vsC600/M0/max}{0.016}
\atrset{eta/ses2/B600offset/M0E/max}{0.012}
\atrset{eta/ses2/B600offset/b1err/min}{5}
\atrset{eta/ses2/B600offset/b1err/max}{7}
\atrset{eta/ses2/B600offset/b1err/range}{5--7}
\atrset{eta/b1/ses1/GM/min}{0.93}
\atrset{eta/b1/ses1/GM/max}{0.96}
\atrset{eta/b1/ses1/GM/range}{0.93--0.96}
\atrset{eta/b1/ses2/GM/min}{0.91}
\atrset{eta/b1/ses2/GM/max}{0.93}
\atrset{eta/b1/ses2/GM/range}{0.91--0.93}
\atrset{eta/b1res/B600/min}{+0.013}
\atrset{eta/b1res/B600/max}{+0.027}
\atrset{eta/b1res/B600/range}{+0.013--+0.027}
\atrset{eta/b1res/others/var}{0.021}
\atrset{eta/b1res/others/max}{0.02}
\atrset{eta/sa2rage/lower/min}{0.8}
\atrset{eta/sa2rage/lower/max}{2.9}
\atrset{eta/sa2rage/lower/range}{0.8--2.9}
\atrset{eta/regions/ses1/n}{392}
\atrset{eta/regions/ses1/a}{1.015}
\atrset{eta/regions/ses1/negb}{0.189}
\atrset{eta/regions/ses1/r}{-0.64}
\atrset{eta/regions/ses1/noBG/a}{1.017}
\atrset{eta/regions/ses1/noBG/negb}{0.193}
\atrset{eta/regions/ses1/precision}{0.016}
\atrset{eta/regions/ses1/cortex/resid}{+0.009}
\atrset{eta/regions/ses1/cortex/b1/min}{0.75}
\atrset{eta/regions/ses1/cortex/b1/max}{1.11}
\atrset{eta/regions/ses1/cortex/b1/range}{0.75--1.11}
\atrset{eta/regions/ses1/cortex/b1corr}{+0.01}
\atrset{eta/regions/ses1/nuclei/resid/min}{0.018}
\atrset{eta/regions/ses1/nuclei/resid/max}{0.024}
\atrset{eta/regions/ses1/nuclei/resid/range}{0.018--0.024}
\atrset{eta/regions/ses1/nuclei/resid/approx}{0.02}
\atrset{eta/regions/ses1/pallidum/resid}{+0.020}
\atrset{eta/regions/ses1/thalamus/resid}{+0.022}
\atrset{eta/regions/ses1/ventralDC/resid}{-0.004}
\atrset{eta/regions/ses1/nuclei/dR1/min}{0.005}
\atrset{eta/regions/ses1/nuclei/dR1/max}{0.023}
\atrset{eta/regions/ses1/nuclei/dR1/range}{0.005--0.023}
\atrset{eta/regions/ses1/nuclei/dR1pct/min}{2}
\atrset{eta/regions/ses1/nuclei/dR1pct/max}{3}
\atrset{eta/regions/ses1/nuclei/dR1pct/range}{2--3}
\atrset{eta/regions/ses1/nuclei/sdME/min}{0.007}
\atrset{eta/regions/ses1/nuclei/sdME/max}{0.009}
\atrset{eta/regions/ses1/nuclei/sdME/range}{0.007--0.009}
\atrset{eta/regions/ses1/nuclei/sdmin/min}{0.005}
\atrset{eta/regions/ses1/nuclei/sdmin/max}{0.007}
\atrset{eta/regions/ses1/nuclei/sdmin/range}{0.005--0.007}
\atrset{eta/regions/ses1/nuclei/sdM0/min}{0.030}
\atrset{eta/regions/ses1/nuclei/sdM0/max}{0.051}
\atrset{eta/regions/ses1/nuclei/sdM0/range}{0.030--0.051}
\atrset{eta/regions/ses1/nuclei/b1/min}{1.06}
\atrset{eta/regions/ses1/nuclei/b1/max}{1.11}
\atrset{eta/regions/ses1/nuclei/b1/range}{1.06--1.11}
\atrset{eta/regions/ses1/cerebellum/below/min}{0.021}
\atrset{eta/regions/ses1/cerebellum/below/max}{0.035}
\atrset{eta/regions/ses1/cerebellum/below/range}{0.021--0.035}
\atrset{eta/regions/ses1/cerebellum/sdmin/min}{0.015}
\atrset{eta/regions/ses1/cerebellum/sdmin/max}{0.022}
\atrset{eta/regions/ses1/cerebellum/sdmin/range}{0.015--0.022}
\atrset{eta/regions/ses2/n}{374}
\atrset{eta/regions/ses2/a}{0.990}
\atrset{eta/regions/ses2/negb}{0.164}
\atrset{eta/regions/ses2/r}{-0.59}
\atrset{eta/regions/ses2/noBG/a}{1.003}
\atrset{eta/regions/ses2/noBG/negb}{0.183}
\atrset{eta/regions/ses2/precision}{0.035}
\atrset{eta/regions/ses2/cortex/resid}{-0.002}
\atrset{eta/regions/ses2/cortex/b1/min}{0.71}
\atrset{eta/regions/ses2/cortex/b1/max}{1.09}
\atrset{eta/regions/ses2/cortex/b1/range}{0.71--1.09}
\atrset{eta/regions/ses2/cortex/b1corr}{+0.24}
\atrset{eta/regions/ses2/nuclei/resid/min}{0.007}
\atrset{eta/regions/ses2/nuclei/resid/max}{0.021}
\atrset{eta/regions/ses2/nuclei/resid/range}{0.007--0.021}
\atrset{eta/regions/ses2/nuclei/resid/approx}{0.02}
\atrset{eta/regions/ses2/pallidum/resid}{+0.021}
\atrset{eta/regions/ses2/thalamus/resid}{+0.021}
\atrset{eta/regions/ses2/ventralDC/resid}{+0.008}
\atrset{eta/regions/ses2/offset}{-0.008}
\atrset{eta/nucleik/kbest/min}{0.975}
\atrset{eta/nucleik/kbest/max}{1.050}
\atrset{eta/nucleik/kbest/range}{0.975--1.050}
\atrset{eta/nucleik/lower/min}{3}
\atrset{eta/nucleik/lower/max}{9}
\atrset{eta/nucleik/lower/range}{3--9}
\atrset{eta/nucleik/sdratio/min}{1.2}
\atrset{eta/nucleik/sdratio/max}{3.8}
\atrset{eta/nucleik/sdratio/range}{1.2--3.8}
\atrset{eta/pd/ses1/M0/WM/sd}{0.009}
\atrset{eta/pd/ses1/M0/WM/loo}{0.6}
\atrset{eta/pd/ses1/M0/WM/ratio/min}{0.81}
\atrset{eta/pd/ses1/M0/WM/ratio/max}{0.85}
\atrset{eta/pd/ses1/M0/WM/ratio/range}{0.81--0.85}
\atrset{eta/pd/ses1/M0/CSF/sd}{0.046}
\atrset{eta/pd/ses1/M0/CSF/loo}{3.9}
\atrset{eta/pd/ses1/M0/CSF/ratio/min}{1.19}
\atrset{eta/pd/ses1/M0/CSF/ratio/max}{1.41}
\atrset{eta/pd/ses1/M0/CSF/ratio/range}{1.19--1.41}
\atrset{eta/pd/ses1/MB/WM/sd}{0.009}
\atrset{eta/pd/ses1/MB/WM/loo}{0.8}
\atrset{eta/pd/ses1/MB/WM/ratio/min}{0.81}
\atrset{eta/pd/ses1/MB/WM/ratio/max}{0.85}
\atrset{eta/pd/ses1/MB/WM/ratio/range}{0.81--0.85}
\atrset{eta/pd/ses1/MB/CSF/sd}{0.033}
\atrset{eta/pd/ses1/MB/CSF/loo}{3.1}
\atrset{eta/pd/ses1/MB/CSF/ratio/min}{1.20}
\atrset{eta/pd/ses1/MB/CSF/ratio/max}{1.37}
\atrset{eta/pd/ses1/MB/CSF/ratio/range}{1.20--1.37}
\atrset{eta/pd/ses1/ME/WM/sd}{0.004}
\atrset{eta/pd/ses1/ME/WM/loo}{0.4}
\atrset{eta/pd/ses1/ME/WM/ratio/min}{0.82}
\atrset{eta/pd/ses1/ME/WM/ratio/max}{0.85}
\atrset{eta/pd/ses1/ME/WM/ratio/range}{0.82--0.85}
\atrset{eta/pd/ses1/ME/CSF/sd}{0.015}
\atrset{eta/pd/ses1/ME/CSF/loo}{0.7}
\atrset{eta/pd/ses1/ME/CSF/ratio/min}{1.13}
\atrset{eta/pd/ses1/ME/CSF/ratio/max}{1.27}
\atrset{eta/pd/ses1/ME/CSF/ratio/range}{1.13--1.27}
\atrset{eta/pd/ses2/M0/WM/sd}{0.008}
\atrset{eta/pd/ses2/M0/WM/loo}{1.1}
\atrset{eta/pd/ses2/M0/WM/ratio/min}{0.81}
\atrset{eta/pd/ses2/M0/WM/ratio/max}{0.85}
\atrset{eta/pd/ses2/M0/WM/ratio/range}{0.81--0.85}
\atrset{eta/pd/ses2/M0/CSF/sd}{0.029}
\atrset{eta/pd/ses2/M0/CSF/loo}{3.3}
\atrset{eta/pd/ses2/M0/CSF/ratio/min}{1.18}
\atrset{eta/pd/ses2/M0/CSF/ratio/max}{1.32}
\atrset{eta/pd/ses2/M0/CSF/ratio/range}{1.18--1.32}
\atrset{eta/pd/ses2/MB/WM/sd}{0.009}
\atrset{eta/pd/ses2/MB/WM/loo}{1.6}
\atrset{eta/pd/ses2/MB/WM/ratio/min}{0.82}
\atrset{eta/pd/ses2/MB/WM/ratio/max}{0.85}
\atrset{eta/pd/ses2/MB/WM/ratio/range}{0.82--0.85}
\atrset{eta/pd/ses2/MB/CSF/sd}{0.049}
\atrset{eta/pd/ses2/MB/CSF/loo}{5.0}
\atrset{eta/pd/ses2/MB/CSF/ratio/min}{1.14}
\atrset{eta/pd/ses2/MB/CSF/ratio/max}{1.32}
\atrset{eta/pd/ses2/MB/CSF/ratio/range}{1.14--1.32}
\atrset{eta/pd/ses2/ME/WM/sd}{0.007}
\atrset{eta/pd/ses2/ME/WM/loo}{1.2}
\atrset{eta/pd/ses2/ME/WM/ratio/min}{0.81}
\atrset{eta/pd/ses2/ME/WM/ratio/max}{0.85}
\atrset{eta/pd/ses2/ME/WM/ratio/range}{0.81--0.85}
\atrset{eta/pd/ses2/ME/CSF/sd}{0.023}
\atrset{eta/pd/ses2/ME/CSF/loo}{2.4}
\atrset{eta/pd/ses2/ME/CSF/ratio/min}{1.13}
\atrset{eta/pd/ses2/ME/CSF/ratio/max}{1.24}
\atrset{eta/pd/ses2/ME/CSF/ratio/range}{1.13--1.24}
\atrset{eta/mtv/n}{377}
\atrset{eta/mtv/R1/r}{-0.64}
\atrset{eta/mtv/R1/rms}{0.021}
\atrset{eta/mtv/MTV/r}{-0.46}
\atrset{eta/mtv/MTV/rms}{0.024}
\atrset{eta/readoutmt/corr/min}{-0.83}
\atrset{eta/readoutmt/corr/max}{+0.92}
\atrset{eta/readoutmt/corr/range}{-0.83--+0.92}
\atrset{eta/noise/A900/min}{1.7}
\atrset{eta/noise/A900/max}{1.8}
\atrset{eta/noise/A900/range}{1.7--1.8}
\atrset{eta/nlm09/rise/min}{0.001}
\atrset{eta/nlm09/rise/max}{0.011}
\atrset{eta/nlm09/sd/before/min}{0.005}
\atrset{eta/nlm09/sd/before/max}{0.006}
\atrset{eta/nlm09/sd/before/range}{0.005--0.006}
\atrset{eta/nlm09/sd/after/min}{0.006}
\atrset{eta/nlm09/sd/after/max}{0.007}
\atrset{eta/nlm09/sd/after/range}{0.006--0.007}
\atrset{eta/nlm06/rise/B600/min}{0.003}
\atrset{eta/nlm06/rise/B600/max}{0.004}
\atrset{eta/nlm06/rise/B600/range}{0.003--0.004}
\atrset{eta/nlm06/rise/CA/min}{0.008}
\atrset{eta/nlm06/rise/CA/max}{0.013}
\atrset{eta/nlm06/rise/CA/range}{0.008--0.013}
\atrset{eta/nlm06/GM/max}{0.003}
\atrset{eta/nlm06/fraction}{29}
\atrset{eta/bias/WM/min}{0.07}
\atrset{eta/bias/WM/max}{0.24}
\atrset{eta/bias/WM/range}{0.07--0.24}
\atrset{eta/bias/WM/pct/min}{7}
\atrset{eta/bias/WM/pct/max}{22}
\atrset{eta/bias/WM/pct/range}{7--22}
\atrset{eta/bias/GM/min}{0.04}
\atrset{eta/bias/GM/max}{0.12}
\atrset{eta/bias/GM/range}{0.04--0.12}
\atrset{eta/bias/GM/pct/min}{6}
\atrset{eta/bias/GM/pct/max}{17}
\atrset{eta/bias/GM/pct/range}{6--17}
\atrset{eta/bias/CSF/pctmax}{3}
\atrset{eta/pool/eta0}{0.97}
\atrset{eta/pool/s00/WM}{0.17}
\atrset{eta/pool/s00/GM}{0.10}
\atrset{eta/pool/s03/WM}{0.13}
\atrset{eta/pool/s03/GM}{0.07}
\atrset{eta/pool/deta/WM}{0.164}
\atrset{eta/pool/sMT/WM}{0.3}
\atrset{eta/pool/deta/GM}{0.095}
\atrset{eta/pool/sMT/GM}{0.4}
\atrset{eta/pool/deta/ratio}{1.7}
\atrset{eta/pool/mpf/ratio}{1.9}
\atrset{eta/pool/wShort/GM/min}{4}
\atrset{eta/pool/wShort/GM/max}{6}
\atrset{eta/pool/wShort/GM/range}{4--6}
\atrset{eta/iron/dR1/min}{0.05}
\atrset{eta/iron/dR1/max}{0.09}
\atrset{eta/iron/dR1/range}{0.05--0.09}
\atrset{eta/iron/deta/min}{0.011}
\atrset{eta/iron/deta/max}{0.018}
\atrset{eta/iron/deta/range}{0.011--0.018}
\atrset{eta/slab/edge/min}{0.81}
\atrset{eta/slab/edge/max}{0.84}
\atrset{eta/slab/edge/range}{0.81--0.84}
\atrset{eta/slab/edgeloss/min}{16}
\atrset{eta/slab/edgeloss/max}{19}
\atrset{eta/slab/edgeloss/range}{16--19}
\atrset{eta/slab/centre/min}{0.99}
\atrset{eta/slab/centre/max}{1.04}
\atrset{eta/slab/centre/range}{0.99--1.04}
\atrset{eta/slab/nonsel/min}{0.98}
\atrset{eta/slab/nonsel/max}{1.06}
\atrset{eta/slab/nonsel/range}{0.98--1.06}
\atrset{eta/acq/matrix/900}{256 \times 240 \times 192}
\atrset{eta/acq/matrix/600}{384 \times 360 \times 256}
\atrset{eta/acq/matrix/sa2rage}{64 \times 60 \times 48}
\atrset{eta/acq/fov/900}{230 \times 215.6 \times 172.8}
\atrset{eta/acq/fov/600}{230 \times 215.6 \times 153.6}
\atrset{eta/acq/grappa}{2}
\atrset{eta/acq/pf}{6/8}
\atrset{eta/acq/ses0/ES}{7.18}
\atrset{eta/acq/ses0/TE}{2.87}
\atrset{eta/acq/ses0/TI1}{366}
\atrset{eta/kspace/TI1}{370}
\atrset{eta/kspace/nexcLate}{9}
\atrset{eta/kspace/kfrac}{10}
\atrset{eta/acq/channels}{32}
\atrset{eta/acq/fatnav}{4}
\atrset{eta/b1src/top}{2}
\atrset{eta/b1src/shareB/sa2/min}{55}
\atrset{eta/b1src/shareB/sa2/max}{60}
\atrset{eta/b1src/shareB/sa2/range}{55--60}
\atrset{eta/b1src/shareB/mp2/min}{42}
\atrset{eta/b1src/shareB/mp2/max}{46}
\atrset{eta/b1src/shareB/mp2/range}{42--46}
\atrset{eta/b1src/BA/sa2/min}{0.064}
\atrset{eta/b1src/BA/sa2/max}{0.078}
\atrset{eta/b1src/BA/sa2/range}{0.064--0.078}
\atrset{eta/b1src/BA/mp2/min}{0.012}
\atrset{eta/b1src/BA/mp2/max}{0.015}
\atrset{eta/b1src/BA/mp2/range}{0.012--0.015}
\atrset{eta/b1src/AC/sa2/min}{0.022}
\atrset{eta/b1src/AC/sa2/max}{0.050}
\atrset{eta/b1src/AC/sa2/range}{0.022--0.050}
\atrset{eta/b1src/AC/mp2/min}{0.009}
\atrset{eta/b1src/AC/mp2/max}{0.039}
\atrset{eta/b1src/AC/mp2/range}{0.009--0.039}
\atrset{eta/b1src/sdTop/sa2/min}{0.043}
\atrset{eta/b1src/sdTop/sa2/max}{0.065}
\atrset{eta/b1src/sdTop/sa2/range}{0.043--0.065}
\atrset{eta/b1src/sdTop/mp2/min}{0.014}
\atrset{eta/b1src/sdTop/mp2/max}{0.028}
\atrset{eta/b1src/sdTop/mp2/range}{0.014--0.028}
\atrset{eta/b1src/stillTop/min}{3}
\atrset{eta/b1src/stillTop/max}{18}
\atrset{eta/b1src/stillTop/range}{3--18}
\atrset{eta/b1src/sdAll/sa2/min}{0.0060}
\atrset{eta/b1src/sdAll/sa2/max}{0.0080}
\atrset{eta/b1src/sdAll/sa2/range}{0.0060--0.0080}
\atrset{eta/b1src/sdAll/mp2/min}{0.0053}
\atrset{eta/b1src/sdAll/mp2/max}{0.0078}
\atrset{eta/b1src/sdAll/mp2/range}{0.0053--0.0078}
\atrset{eta/b1src/sdAll/sub03/sa2}{0.0060}
\atrset{eta/b1src/sdAll/sub03/mp2}{0.0078}
\atrset{eta/b1src/b1Top/min}{0.83}
\atrset{eta/b1src/b1Top/max}{0.90}
\atrset{eta/b1src/b1Top/range}{0.83--0.90}
\atrset{eta/b1src/b1All/min}{0.91}
\atrset{eta/b1src/b1All/max}{0.93}
\atrset{eta/b1src/b1All/range}{0.91--0.93}
\atrset{eta/b1src/sens/A600}{+0.03}
\atrset{eta/b1src/sens/B600}{-0.32}
\atrset{eta/b1src/sens/C600}{-0.05}
\atrset{eta/b1src/dip/radius}{10}
\atrset{eta/b1src/dip/pct}{10}
\atrset{eta/b1src/dip/sa2s6/fracTop/min}{41}
\atrset{eta/b1src/dip/sa2s6/fracTop/max}{71}
\atrset{eta/b1src/dip/sa2s6/fracTop/range}{41--71}
\atrset{eta/b1src/dip/sa2s6/fracRest/min}{10}
\atrset{eta/b1src/dip/sa2s6/fracRest/max}{14}
\atrset{eta/b1src/dip/sa2s6/fracRest/range}{10--14}
\atrset{eta/b1src/dip/mp2/fracTop/min}{31}
\atrset{eta/b1src/dip/mp2/fracTop/max}{46}
\atrset{eta/b1src/dip/mp2/fracTop/range}{31--46}
\atrset{eta/b1src/dip/mp2/fracRest/min}{19}
\atrset{eta/b1src/dip/mp2/fracRest/max}{27}
\atrset{eta/b1src/dip/mp2/fracRest/range}{19--27}
\atrset{eta/wmspread/900/min}{1.1}
\atrset{eta/wmspread/900/max}{1.4}
\atrset{eta/wmspread/900/range}{1.1--1.4}
\atrset{eta/cortex/dB1/robust/max}{0.003}
\atrset{eta/cortex/dB1/DE900/min}{0.006}
\atrset{eta/cortex/dB1/DE900/max}{0.019}
\atrset{eta/cortex/dB1/DE900/range}{0.006--0.019}
\atrset{eta/cortex/dB1/A600/min}{0.006}
\atrset{eta/cortex/dB1/A600/max}{0.010}
\atrset{eta/cortex/dB1/A600/range}{0.006--0.010}
\atrset{eta/cortex/dB1/B600/min}{0.022}
\atrset{eta/cortex/dB1/B600/max}{0.038}
\atrset{eta/cortex/dB1/B600/range}{0.022--0.038}
\atrset{eta/cortex/sd/M0/min}{0.025}
\atrset{eta/cortex/sd/M0/max}{0.030}
\atrset{eta/cortex/sd/M0/range}{0.025--0.030}
\atrset{eta/cortex/sd/MB/min}{0.023}
\atrset{eta/cortex/sd/MB/max}{0.024}
\atrset{eta/cortex/sd/MB/range}{0.023--0.024}
\atrset{eta/cortex/sd/MBcM0E/min}{0.017}
\atrset{eta/cortex/sd/MBcM0E/max}{0.021}
\atrset{eta/cortex/sd/MBcM0E/range}{0.017--0.021}
\atrset{eta/cortex/sd/ME/min}{0.010}
\atrset{eta/cortex/sd/ME/max}{0.012}
\atrset{eta/cortex/sd/ME/range}{0.010--0.012}
\atrset{eta/volume/sd/M0/min}{0.029}
\atrset{eta/volume/sd/M0/max}{0.032}
\atrset{eta/volume/sd/M0/range}{0.029--0.032}
\atrset{eta/volume/sd/ME/min}{0.009}
\atrset{eta/volume/sd/ME/max}{0.009}
\atrset{eta/volume/sd/ME/range}{0.009}
\atrset{eta/wmT1/ME/min}{920}
\atrset{eta/wmT1/ME/max}{990}
\atrset{eta/thickness/d096_080/min}{0.009}
\atrset{eta/thickness/d096_080/max}{0.015}
\atrset{eta/thickness/d096_080/range}{0.009--0.015}
\atrset{eta/sa2rage/t1bias/CSF/max}{2.5}
\atrset{motion/leastSubject}{3}
\atrset{motion/sphereRadius}{80}
\atrset{motion/sub-01/meanRMS}{0.46}
\atrset{motion/sub-02/meanRMS}{0.48}
\atrset{motion/sub-03/meanRMS}{0.32}
\atrset{fig1/fold}{0.42}
\atrset{fig1/kink}{1.31}
\atrset{fig1/wrap}{0.11}
\atrset{fig1/offset}{0.08}
\atrset{fig1/uniw/lo}{0.29}
\atrset{fig1/uniw/hi}{0.59}
\atrset{fig1/dsrw/lo}{1.11}
\atrset{fig1/dsrw/hi}{1.56}
\atrset{fig1/R1max}{5}
\atrset{fig1/R1min}{0.02}
\atrset{fig3/main/subject}{2}
\atrset{fig3/si1/subject}{1}
\atrset{fig3/si2/subject}{3}
\atrset{fig4/subject}{3}
\atrset{fig4/csf/UNI1D}{0.42}
\atrset{fig4/csf/ATR1D}{0.26}
\atrset{fig4/wm/UNI1D}{1.07}
\atrset{fig4/wm/ATR1D}{1.18}
\atrset{fig4/uniw2d/wm_frac_gt005}{20}
\atrset{fig4/region1/position}{3.7}
\atrset{fig4/region2/position}{27}
\atrset{fig4/region1/grey/lo}{0}
\atrset{fig4/region1/grey/hi}{1.0}
\atrset{fig4/region2/grey/lo}{0.1}
\atrset{fig4/region2/grey/hi}{1.4}
\atrset{lit/vendorEta}{0.96}
\atrset{lit/callaghan2015/beta0}{0.268}
\atrset{lit/callaghan2015/beta2}{0.0025}
\atrset{lit/pallidumR2star/excess/1}{22}
\atrset{lit/pallidumR2star/excess/2}{35}
\atrset{lit/pallidumR2star/excess/range}{22--35}
\atrset{lit/barbosa2015/R2star/GP}{50.0}
\atrset{lit/weiskopf2013/R2star/GM}{15.2}
\atrset{lit/yarnykh/T2B/WM}{9.7}
\atrset{lit/yarnykh/T2B/CN}{9.3}
\atrset{lit/vangelderen2016/satMP}{87}
\atrset{lit/vangelderen2016/fastT1}{83}
\atrset{lit/vangelderen2016/minTI/1}{176}
\atrset{lit/vangelderen2016/minTI/2}{299}
\atrset{lit/vangelderen2016/minTI/range}{176--299}
\atrset{lit/rioux2016/shortT1}{48}
\atrset{lit/rioux2016/shortWeight}{9}
\atrset{lit/rioux2016/longT1}{939}
\atrset{lit/rioux2016/field}{3.0}
\atrset{lit/rioux2016/mp2rageUnder}{90}
\atrset{lit/yarnykh/mpf/WM}{12.8}
\atrset{lit/yarnykh/mpf/GM}{6.7}
\atrset{lit/yarnykh/field}{3}
\atrset{lit/sabati2013/water/WM}{0.70}
\atrset{lit/sabati2013/water/GM}{0.80}
\atrset{lit/sabati2013/water/CSF}{1.00}
\atrset{lit/sabati2013/ratio/WM}{0.87}
\atrset{lit/sabati2013/ratio/CSF}{1.25}
\atrset{lit/eta0/1}{0.96}
\atrset{lit/eta0/2}{1.00}
\atrset{lit/eta0/range}{0.96--1.00}
\atrset{lit/rioux2016/eta/1}{0.78}
\atrset{lit/rioux2016/eta/2}{0.82}
\atrset{lit/rioux2016/eta/range}{0.78--0.82}
\atrset{lit/fastT1/1}{48}
\atrset{lit/fastT1/2}{92}
\atrset{lit/fastT1/range}{48--92}
\atrset{lit/boundRemain/1}{0.13}
\atrset{lit/boundRemain/2}{0.31}
\atrset{lit/boundRemain/range}{0.13--0.31}
\atrset{lit/olsson2025/HS/a}{1.044}
\atrset{lit/olsson2025/HS/negb}{0.448}
\atrset{lit/olsson2025/TRFOCI/a}{1.021}
\atrset{lit/olsson2025/TRFOCI/negb}{0.399}
\atrset{lit/olsson2025/finv/WM}{0.73}
\atrset{lit/olsson2025/finv/GM}{0.84}
\atrset{lit/olsson2025/field}{7}
\atrset{lit/olsson2025/wmBias/fixed}{21}
\atrset{lit/olsson2025/wmBias/model}{4}
\atrset{lit/olsson2025/multiprot/spread}{1.4}
\atrset{lit/olsson2025/vendorOver}{11}
\atrset{lit/asslander2025/wmT1/1}{0.6}
\atrset{lit/asslander2025/wmT1/2}{1.1}
\atrset{lit/asslander2025/wmT1/range}{0.6--1.1}
\atrset{lit/asslander2025/explainedLit}{62}
\atrset{lit/asslander2025/explainedVivo}{70}
\atrset{lit/reynolds2023/aL}{1.784}
\atrset{lit/reynolds2023/eta}{0.78}
\atrset{lit/reynolds2023/T1L}{0.996}
\atrset{lit/reynolds2023/T1S}{92}
\atrset{lit/reynolds2023/T1sat}{1.013}
\atrset{lit/reynolds2023/field}{3}
\atrset{nulling/count}{11}
\atrset{nulling/countword}{eleven}
\atrset{nulling/foldkink/min}{7}
\atrset{nulling/foldkink/max}{13}
\atrset{nulling/dsrkink/min}{7}
\atrset{nulling/dsrkink/max}{8}
\atrset{nulling/atr/min}{94}
\atrset{nulling/atr/max}{105}
\atrset{med/A900/WM/UNI1D/min}{1.05}
\atrset{med/A900/WM/UNI1D/max}{1.07}
\atrset{med/A900/WM/ATR/min}{1.11}
\atrset{med/A900/WM/ATR/max}{1.18}
\atrset{med/A600/WM/UNI1D/min}{1.06}
\atrset{med/A600/WM/UNI1D/max}{1.12}
\atrset{med/A600/WM/ATR/min}{1.09}
\atrset{med/A600/WM/ATR/max}{1.15}
\atrset{med/uni_vs_atr/maxdiff}{0.01}
\atrset{sd/GM/ATR/min}{0.007}
\atrset{sd/GM/ATR/max}{0.014}
\atrset{sd/GM/ATRcorr/ses-1/min}{0.003}
\atrset{sd/GM/ATRcorr/ses-1/max}{0.004}
\atrset{sd/GM/ATRcorr/ses-2/min}{0.012}
\atrset{sd/GM/ATRcorr/ses-2/max}{0.016}
\atrset{sd/WM/ATR/min}{0.037}
\atrset{sd/WM/ATR/max}{0.045}
\atrset{sd/WM/ATRcorr/ses-1/min}{0.005}
\atrset{sd/WM/ATRcorr/ses-1/max}{0.008}
\atrset{sd/WM/ATRcorr/ses-2/min}{0.013}
\atrset{sd/WM/ATRcorr/ses-2/max}{0.015}
\atrset{med/WM/ATR/maxrange}{0.09}
\atrset{fold/A900/uni1}{0.32}
\atrset{fold/A900/uni2}{1.15}
\atrset{fold/A900/dsr1}{0.55}
\atrset{fold/B900/uni1}{0.42}
\atrset{fold/B900/dsr1}{0.11}
\atrset{fold/B900/dsr2}{1.31}
\atrset{fold/B900/wrap1}{0.11}
\atrset{fold/C900/uni1}{0.53}
\atrset{fold/C900/dsr1}{0.13}
\atrset{fold/C900/dsr2}{1.73}
\atrset{fold/C900/wrap1}{0.13}
\atrset{fold/A600/uni1}{0.07}
\atrset{fold/A600/uni2}{1.30}
\atrset{fold/A600/dsr1}{0.47}
\atrset{fold/B600/dsr1}{0.95}
\atrset{fold/C600/uni1}{0.37}
\atrset{fold/C600/dsr1}{0.08}
\atrset{fold/C600/dsr2}{1.17}
\atrset{fold/C600/wrap1}{0.08}
\atrset{folds/count}{11}
\atrset{folds/inCSF}{3}
\atrset{folds/inGM}{0}
\atrset{folds/inWM}{4}
\atrset{folds/CSFGM}{3}
\atrset{folds/GMWM}{1}
\atrset{wrap/max}{0.13}
\atrset{b1sens/B600/GM}{9}
\atrset{b1sens/B600/WM}{4}
\atrset{b1sens/others/max}{2}
\atrset{folds/countword}{eleven}
\atrset{folds/inCSFword}{three}
\atrset{folds/inWMword}{four}
\atrset{folds/CSFGMword}{three}
\atrset{folds/GMWMword}{one}
\atrset{range/CSF/p10}{0.14}
\atrset{range/CSF/p90}{0.43}
\atrset{range/GM/p10}{0.58}
\atrset{range/GM/p90}{0.87}
\atrset{range/WM/p10}{1.03}
\atrset{range/WM/p90}{1.34}
\atrset{prot/ses-1/TR}{5}
\atrset{prot/ses-1/ES}{7.26}
\atrset{prot/ses-1/matrix}{256\times240\times192}
\atrset{prot/ses-1/partitions}{144}
\atrset{prot/ses-1/beforeCentre}{48}
\atrset{prot/ses-2/TR}{6}
\atrset{prot/ses-2/ES}{8.3}
\atrset{prot/ses-2/matrix}{384\times360\times256}
\atrset{prot/ses-2/partitions}{192}
\atrset{prot/ses-2/beforeCentre}{64}
\atrset{eta/region/nlm/ctrl/1}{28}
\atrset{eta/region/nlm/ctrl/2}{30}
\atrset{eta/region/nlm/sys/1}{0}
\atrset{eta/region/nlm/sys/2}{8}
\atrset{eta/region/besteta/resid900}{-0.05}
\atrset{eta/region/besteta/sd900/1}{0.010}
\atrset{eta/region/besteta/sd900/2}{0.030}
\atrset{eta/region/besteta/sdctrl900}{0.005}
\atrset{eta/region/besteta/ratio900/1}{2}
\atrset{eta/region/besteta/ratio900/2}{6}
\atrset{eta/region/besteta/resid600}{-0.01}
\atrset{eta/region/besteta/sd600/1}{0.028}
\atrset{eta/region/besteta/sd600/2}{0.052}
\atrset{eta/region/besteta/sdctrl600}{0.010}
\atrset{eta/region/besteta/ratio600/1}{3}
\atrset{eta/region/besteta/ratio600/2}{5}
\atrset{eta/region/jointdeta/max}{0.02}
\atrset{eta/region/jointdeta/maxfossa}{0.02}
\atrset{eta/region/pv/pure900}{0.0174}
\atrset{eta/region/pv/mixed900}{0.0170}
\atrset{eta/region/pv/pure600}{0.0227}
\atrset{eta/region/pv/mixed600}{0.0230}
\atrset{eta/region/pv/ratio/1}{0.83}
\atrset{eta/region/pv/ratio/2}{1.01}
\atrset{eta/region/ofc/df/1}{44}
\atrset{eta/region/ofc/df/2}{94}
\atrset{eta/region/ofc/grad/1}{5.7}
\atrset{eta/region/ofc/grad/2}{9.2}
\atrset{eta/region/ofc/rhograd/1}{0.34}
\atrset{eta/region/ofc/rhograd/2}{0.60}
\atrset{eta/region/ofc/dfratio/1}{1.2}
\atrset{eta/region/ofc/dfratio/2}{3.1}
\atrset{eta/region/ofc/gradratio/1}{2.3}
\atrset{eta/region/ofc/gradratio/2}{4.5}
\atrset{eta/region/ctx/df/1}{24}
\atrset{eta/region/ctx/df/2}{36}
\atrset{eta/region/ctx/grad/1}{1.9}
\atrset{eta/region/ctx/grad/2}{2.6}
\atrset{eta/region/cereb/df/1}{7}
\atrset{eta/region/cereb/df/2}{20}
\atrset{eta/region/cereb/grad/1}{1.3}
\atrset{eta/region/cereb/grad/2}{1.8}
\atrset{eta/region/cereb/rhogradmax}{0.33}
\atrset{eta/region/ctrl/r2b1/1}{18}
\atrset{eta/region/ctrl/r2b1/2}{84}
\atrset{eta/region/fossa/rhoz/1}{-0.9}
\atrset{eta/region/fossa/rhoz/2}{-0.6}
\atrset{eta/region/fossa/r2b1/1}{72}
\atrset{eta/region/fossa/r2b1/2}{95}
\atrset{eta/region/fossa/r2eta/1}{9}
\atrset{eta/region/fossa/r2eta/2}{34}
\atrset{eta/region/ofc/r2b1/1}{60}
\atrset{eta/region/ofc/r2b1/2}{92}
\atrset{eta/region/ofc/r2eta/1}{26}
\atrset{eta/region/ofc/r2eta/2}{64}
\atrset{eta/region/hg/cereb/pg/1}{-0.30}
\atrset{eta/region/hg/cereb/pg/2}{0.11}
\atrset{eta/region/hg/cereb/pz/1}{-0.74}
\atrset{eta/region/hg/cereb/pz/2}{-0.53}
\atrset{eta/region/hg/fossa/pg/1}{-0.21}
\atrset{eta/region/hg/fossa/pg/2}{0.28}
\atrset{eta/region/hg/fossa/pz/1}{-0.65}
\atrset{eta/region/hg/fossa/pz/2}{-0.43}
\atrset{eta/region/hg/bs1/pg/1}{0.59}
\atrset{eta/region/hg/bs1/pg/2}{0.61}
\atrset{eta/region/hg/bs1/pgdb/1}{-0.10}
\atrset{eta/region/hg/bs1/pgdb/2}{0.10}
\atrset{eta/region/hg/bsother/pg/1}{-0.13}
\atrset{eta/region/hg/bsother/pg/2}{-0.01}
\atrset{eta/region/hg/bs/pz/1}{-0.94}
\atrset{eta/region/hg/bs/pz/2}{-0.66}
\atrset{eta/region/cereb/dBhigh/1}{1}
\atrset{eta/region/cereb/dBhigh/2}{9}
\atrset{eta/region/cereb/dBlow/1}{14}
\atrset{eta/region/cereb/dBlow/2}{21}
\atrset{eta/region/cereb/B1low/1}{0.84}
\atrset{eta/region/cereb/B1low/2}{0.89}
\atrset{eta/region/cereb/B1high/1}{0.97}
\atrset{eta/region/cereb/B1high/2}{1.01}
\atrset{eta/region/fossa/dev/A900}{$-5.4$/$-2.4$/$+3.4$}
\atrset{eta/region/fossa/dev/B900}{$-14.4$/$-11.0$/$-6.8$}
\atrset{eta/region/fossa/dev/C900}{$-21.9$/$-17.9$/$-15.9$}
\atrset{eta/region/fossa/dev/D900}{$+17.9$/$+14.5$/$+8.4$}
\atrset{eta/region/fossa/dev/E900}{$+24.9$/$+17.1$/$+10.6$}
\atrset{eta/region/fossa/dev/A600}{$-7.2$/$-8.5$/$-7.0$}
\atrset{eta/region/fossa/dev/B600}{$+31.9$/$+26.1$/$+23.6$}
\atrset{eta/region/fossa/dev/C600}{$-21.3$/$-17.2$/$-14.8$}
\atrset{range/pct1}{5}
\atrset{range/pct2}{10}
\atrset{range/pct3}{90}
\atrset{range/pct4}{95}
\atrset{range/lowerpct}{10th}
\atrset{range/upperpct}{90th}          %

\title{The arctan-ratio contrast: MP2RAGE \Rone{} mapping without \Rone-nulling}
\author{Torben Ellegaard Lund, Ryan Sangill and Mads Sloth Vinding\\[6pt]
\small Center of Functionally Integrative Neuroscience, Department of Clinical Medicine,\\
\small Aarhus University, Aarhus, Denmark}
\date{Preprint, \today. Companion manuscript: Lumping magnetisation transfer into the MP2RAGE inversion efficiency yields consistent \Rone{} across protocols and resolutions, arXiv:2612.24524 [physics.med-ph].}

\begin{document}
\newcommand{\legPrinciple}{Principle of the ATR contrast. \textbf{(a)} Each signal pair $(S_2, S_1)$ of \prot{B}{900} is a point in the plane;
these points trace a curve as \Rone{} runs from \atr{fig1/R1min} to \SI{\atr{fig1/R1max}}{\per\second} (colour, same scale as \cref{fig:scatter}), with CSF, GM and WM
(black dots). The angle $\theta$ of the point determines all three contrasts. Blue dashed rays: UNI folds
($S_1=\pm S_2$); green dotted lines: DSR kinks ($S_1=0$, $S_2=0$); grey dashed curve: the antipodal path
$(-S_2,-S_1)$, which gives the same contrasts. Where the curve crosses these lines (open circles), UNI folds (blue
ring, \SI{\atr{fig1/fold}}{\per\second}) or DSR has a kink (green ring, \SI{\atr{fig1/kink}}{\per\second}; black ring, \SI{\atr{fig1/wrap}}{\per\second},
where $S_2=0$, which is also the wrap of ATR). \textbf{(b)} UNI, DSR and ATR as functions of $\theta$: UNI folds at
$\theta=\pm\pi/4$, DSR has kinks at $\theta=0$ and $\pm\pi/2$, and ATR is the identity; the end points
$\theta/\pi=\pm\tfrac12$ are the same point. \textbf{(c)} The \prot{B}{900} curve in the (UNI, DSR) plane, on which the 2D-LUTs search
(grey dashed: all pairs reachable by real signals). The UNI fold and the DSR kink at $S_1=0$ are corners of the curve
(blue and green rings). Noise moves a measured pair inside the curve (filled dots; offset of \atr{fig1/offset} from the
corner, exaggerated for visibility). The UNI-weighted metric (\atr{const/lutWeights/uniWeighted/1}:\atr{const/lutWeights/uniWeighted/2}, blue) finds the curve point with nearly the
same UNI, so a pair inside the fold is moved vertically to one of the two branches (arrows) and assigned
\SI{\atr{fig1/uniw/lo}}{\per\second} or \SI{\atr{fig1/uniw/hi}}{\per\second} (squares), never the \Rone{} of the fold, \SI{\atr{fig1/fold}}{\per\second}. The DSR-weighted metric (\atr{const/lutWeights/dsrWeighted/1}:\atr{const/lutWeights/dsrWeighted/2},
green) moves a pair inside the kink horizontally, to \SI{\atr{fig1/dsrw/lo}}{\per\second} or \SI{\atr{fig1/dsrw/hi}}{\per\second} (squares), never
\SI{\atr{fig1/kink}}{\per\second}. Abbreviations: ATR, arctan-ratio; CSF, cerebrospinal fluid; DSR, difference-sum ratio; GM, grey matter; LUT, look-up table; UNI, unified image; WM, white matter.}
\newcommand{\legCurves}{Transfer curves of UNI, DSR and ATR versus \Rone{} for the \SI{0.9}{\milli\metre} (top) and
\SI{0.6}{\milli\metre} (bottom) protocols (\Bone{} = 1, solid; \Bone{} = \atr{const/B1Variation/1} and \atr{const/B1Variation/2}, dotted; inversion efficiency
$\eta = \atr{const/eta}$). Open circles in the protocol colour mark the \Rone{} of the UNI folds and DSR kinks (values below the UNI and DSR
panels; \prot{B}{600} has no UNI fold below \SI{\atr{const/modelR1Range/2}}{\per\second}). The ATR transfer curve has neither; it is circular, and its wrap (\prot{B}{900},
\prot{C}{900}, \prot{C}{600}) lies below \SI{\atr{wrap/max}}{\per\second}. Shaded: typical \Rone{} ranges of CSF, GM and WM in this study (\atr{range/lowerpct} to
\atr{range/upperpct} percentile of the ATR \Rone{}: \atr{range/CSF/p10}--\atr{range/CSF/p90}, \atr{range/GM/p10}--\atr{range/GM/p90} and \atr{range/WM/p10}--\SI{\atr{range/WM/p90}}{\per\second}). Abbreviations: ATR, arctan-ratio; CSF, cerebrospinal fluid; DSR, difference-sum ratio; GM, grey matter; UNI, unified image; WM, white matter.}
\newcommand{\legHist}{\Rone{} histograms (probability density per unit \Rone{}, in \si{\second}) in the brain of subject \atr{fig3/main/subject} at \SI{0.9}{\milli\metre} (left), \SI{0.6}{\milli\metre}
(middle) and \SI{0.6}{\milli\metre} after non-local-means filtering matched to the noise level at
\SI{0.9}{\milli\metre} (right); in each panel the three protocols are
overlaid. NLM changes the noise statistics; the right column is a noise-matched comparison. Rows 1--4: the four look-ups without correction (\Bone{} = 1, inversion efficiency $\eta = \atr{const/eta}$). Open circles on each
protocol's histogram mark its predicted UNI folds (blue ring; rows 1, 2 and 4) and DSR kinks (green ring; rows 3
and 4), as in \cref{fig:principle,fig:scatter}. The UNI- and DSR-based histograms have gaps at the circles of their
own contrast; the ATR histograms have no gap at any of them. Shaded: typical \Rone{} ranges of CSF, GM and WM, as
in \cref{fig:curves}. Row 5 (shaded): ATR
with the \Bone{} measured with Sa2RAGE and the linear $\eta(\Rone)$ of the companion paper~\cite{companion}, with the
cross-protocol SD of the GM and WM medians. Abbreviations: ATR, arctan-ratio; CSF, cerebrospinal fluid; DSR, difference-sum ratio; GM, grey matter; LUT, look-up table; NLM, non-local means; SD, standard deviation; UNI, unified image; WM, white matter.}
\newcommand{\legScatter}{Where and how the look-ups fail: \prot{A}{900} (\SI{0.9}{\milli\metre}), subject \atr{fig4/subject}, \Bone{} = 1 and inversion
efficiency $\eta = \atr{const/eta}$. Top: signal pairs of all brain voxels in the plane of \cref{fig:principle}a, coloured by the \Rone{}
assigned by the UNI 1D-LUT (left) and the ATR 1D-LUT (right) (banded colour scale). For visualisation only, the common
phase was removed (maximum-likelihood estimate for real $S_1$, $S_2$), and each voxel was divided by a smooth receive field and a tissue
proton density estimated from the other two protocols, so that the voxels scatter around the transfer curve
(coloured by its \Rone{}). Dashed lines: UNI folds ($S_1=\pm S_2$) and DSR kinks ($S_1=0$, $S_2=0$); open circles:
their positions on the curve (blue: UNI fold, green: DSR kink). The red and orange frames are the zooms below, which share the axes of the top row (no $S_1$ labels).
Rows: the four look-ups. Columns: \textbf{(1)} sagittal \Rone{} map through the septum pellucidum ($x$ = \SI{\atr{fig4/region1/position}}{\milli\metre};
grey scale \atr{fig4/region1/grey/lo}--\SI{\atr{fig4/region1/grey/hi}}{\per\second}); \textbf{(2)} zoom on the CSF to lower GM range, with the UNI fold at
\SI{\atr{fold/A900/uni1}}{\per\second} (within the CSF range) and the DSR kink at \SI{\atr{fold/A900/dsr1}}{\per\second} (at the CSF/GM
boundary); \textbf{(3)} zoom on
the WM range, with the UNI fold at \SI{\atr{fold/A900/uni2}}{\per\second}; \textbf{(4)} coronal \Rone{} map of the left frontal lobe
($y$ = \SI{\atr{fig4/region2/position}}{\milli\metre}; \atr{fig4/region2/grey/lo}--\SI{\atr{fig4/region2/grey/hi}}{\per\second}). Rings mark errors at a UNI fold (blue) or a DSR kink (green).
With the UNI 1D-LUT, ventricular and sulcal CSF was raised above the lower fold, and WM was flattened below the upper fold.
The UNI-weighted 2D-LUT gave salt-and-pepper errors in CSF and in WM; in CSF it assigned values below those of ATR, which in
the coronal map lie below the grey scale. The DSR-weighted 2D-LUT gave salt-and-pepper errors in the septum pellucidum. The
plotted position of a voxel has exactly the ATR angle (the maximum-likelihood real pair and \cref{eq:atr} give the
same $\theta$), so the ATR bands are rays through the origin, whereas the UNI-based look-ups change \Rone{} abruptly across the fold
rays $S_1=\pm S_2$ and the DSR-weighted look-up across the kink ray $S_1=0$; UNI and DSR also contain the noise power of the
out-of-phase component (in $|I_1|^2+|I_2|^2$ and in the magnitudes), so their bands are less sharp. Abbreviations: ATR, arctan-ratio; CSF, cerebrospinal fluid; DSR, difference-sum ratio; GM, grey matter; LUT, look-up table; UNI, unified image; WM, white matter.}
\newcommand{\legHistSone}{As \cref{fig:hist}, subject \atr{fig3/si1/subject}.}
\newcommand{\legHistSthree}{As \cref{fig:hist}, subject \atr{fig3/si2/subject}.}
\makeatletter
\twocolumn[\begin{@twocolumnfalse}
\maketitle

\begin{abstract}
\noindent\textbf{Purpose:} MP2RAGE \Rone{} is obtained by matching the receive-bias-free unified image (UNI) to a predicted
transfer curve. Non-bijective curves (one UNI value, two \Rone{} values) were previously resolved
with a second contrast, the difference-sum ratio (DSR), in a two-dimensional look-up, allowing protocols robust to
\Bone{} inhomogeneity. However, the UNI transfer curve has folds and the DSR transfer curve kinks, near which \Rone{}
values are never assigned (\Rone-nulling). A contrast without them is introduced.

\noindent\textbf{Theory and Methods:} UNI and DSR are functions of one angle $\theta$ between the two inversion images,
and nulling is noise rectified at folds and kinks. The arctan-ratio (ATR) contrast is the angle itself,
$\mathrm{ATR}=\operatorname{atan2}\!\big(2\,\mathrm{Re}(I_1^{*}I_2),\,|I_2|^2-|I_1|^2\big)/(2\pi)=\theta/\pi$, so its
transfer curve has neither folds nor kinks. Three volunteers were scanned at \SI{3}{\tesla} with six protocols
(\SI{0.9}{\milli\metre} and \SI{0.6}{\milli\metre}) with folds and kinks in the cerebrospinal-fluid (CSF)
and white-matter (WM) ranges and at the CSF/grey-matter boundary. \Rone{} was estimated with UNI and ATR 1D look-up tables
(LUTs) and UNI- and DSR-weighted 2D-LUTs.

\noindent\textbf{Results:} At all \atr{folds/countword} predicted folds and kinks within brain tissue and CSF, the
histogram density of the look-up based on the folding or kinking contrast fell to
\atr{nulling/foldkink/min}--\atr{nulling/foldkink/max}\,\% of its surroundings (ATR:
\atr{nulling/atr/min}--\atr{nulling/atr/max}\,\%). With a UNI fold in the WM range, the UNI 1D-LUT truncated WM and the
UNI-weighted 2D-LUT gave salt-and-pepper errors, whereas ATR maps were continuous.

\noindent\textbf{Conclusion:} The ATR contrast removes \Rone-nulling and the constraint that folds and kinks must lie outside tissue
\Rone{} ranges. It requires only $\mathrm{Re}(I_1^{*}I_2)$, available from complex data or the scanner's UNI and
magnitude images.
\end{abstract}

\noindent\textbf{Keywords:} MP2RAGE, \Rone{} mapping, look-up table, protocol design, quantitative MRI
\bigskip
\end{@twocolumnfalse}]
\makeatother

\section{Introduction}

The longitudinal relaxation rate \Rone{} of cortex is governed mainly by its macromolecular, largely myelin, content
and, to a lesser extent, by its iron content~\cite{stuber2014,callaghan2015}, and maps of cortical \Rone{} are therefore an in vivo index of
myeloarchitecture~\cite{lutti2014,turner2019}. At sub-millimetre resolution they resolve the borders of primary and
higher areas in individuals, in agreement with functional maps~\cite{sereno2013,dick2012,glasser2011}, and the
variation of \Rone{} with cortical depth. Because myelination is shaped by neural activity, the myelin pattern of a cortical area
reflects its microcircuitry and changes with development and experience~\cite{turner2019,fields2015}.
Quantitative cortical \Rone{} maps that are accurate, robust to \Bone{} inhomogeneity and comparable across protocols
and sites are therefore of broad interest (\Bone{}: relative transmit field, actual/nominal flip angle; \Bone{}-robust:
\Rone{} little affected when \Bone{} deviates from 1).

In MP2RAGE~\cite{marques2010}, each adiabatic inversion pulse is followed by two gradient-echo readout trains, at
inversion times \TI[1] and \TI[2] and with flip angles $\alpha_1$ and $\alpha_2$, which give the two inversion images
$I_1$ and $I_2$. Their combination into the unified image (UNI) removes receive-field, proton-density and $T_2^{*}$ effects, and \Rone{} is
obtained by matching UNI to a predicted transfer curve in a one-dimensional look-up table (1D-LUT). This works only
where the transfer curve is bijective, so standard protocols place the UNI fold at an \Rone{} below that of
cerebrospinal fluid (CSF).

The bijectivity requirement restricts protocol design. Parameters that improve \Bone{} robustness,
signal-to-noise ratio (SNR) or contrast, or shorten the scan, often move a fold to an \Rone{} within the tissue range. In
earlier work, we introduced a second MP2RAGE contrast, the difference-sum ratio (DSR), which separates the two branches
of the UNI transfer curve, and resolved the ambiguity with a 2D-LUT on (UNI, DSR)~\cite{ruijters2025}. With this
2D-LUT, a non-bijective protocol, LessBias, became usable. LessBias is \Bone{}-robust: with the excitation amplitude
scaled by $\pm40\,\%$, its grey-matter (GM) \Rone{} was practically unchanged and its white-matter (WM) \Rone{} changed
far less than with a standard protocol, without a \Bone{} map or additional acquisition time.

Near each UNI fold and DSR kink, however, both the 1D-LUT and the 2D-LUT left a range of
\Rone{} values unassigned, a gap in the \Rone{} histogram (\Rone-nulling; Supporting Information of
Ref.~\citenum{ruijters2025}). Depending on the protocol, there are up to two UNI folds and up to two DSR kinks within the
\Rone{} range of brain tissue and CSF (\cref{tab:protocols}). LessBias was therefore designed with its single UNI fold at the upper end of the CSF \Rone{} range, below that of GM,
where few voxels are affected. Other protocols, with a fold or kink within the GM or WM \Rone{} range, remained
unusable.

Whether nulling occurs at the UNI folds or at the DSR kinks depends on the distance metric of the 2D-LUT. Ref.~\citenum{ruijters2025} used a UNI-weighted metric (\atr{const/lutWeights/uniWeighted/1}:\atr{const/lutWeights/uniWeighted/2} for
UNI:DSR), which follows DSR across its kinks but nulls at UNI folds; a DSR-weighted metric (\atr{const/lutWeights/dsrWeighted/1}:\atr{const/lutWeights/dsrWeighted/2}) does the
opposite (\cref{fig:principle}c). Each fails at protocol-dependent \Rone{} values, and the metric cannot be chosen per \Rone{}, because \Rone{} is
the unknown.

Here we show that UNI and DSR are functions of a single angle between the two inversion images, that their folds
and kinks arise in the transformation from signals to contrasts, and that nulling is noise rectified there. We
propose the arctan-ratio (ATR) contrast, which is the angle itself, and demonstrate in vivo at
\SI{0.9}{\milli\metre} and \SI{0.6}{\milli\metre} that it removes nulling. The companion
paper~\cite{companion} uses this wider choice, with two further \SI{0.9}{\milli\metre} protocols, to model the remaining differences with an
\Rone-dependent effective inversion efficiency $\eta(\Rone)$.

\section{Theory}

\subsection{UNI, DSR and ATR as functions of one angle}\label{sec:angle}
\begin{figure*}[t]
\centering
\includegraphics[width=\textwidth]{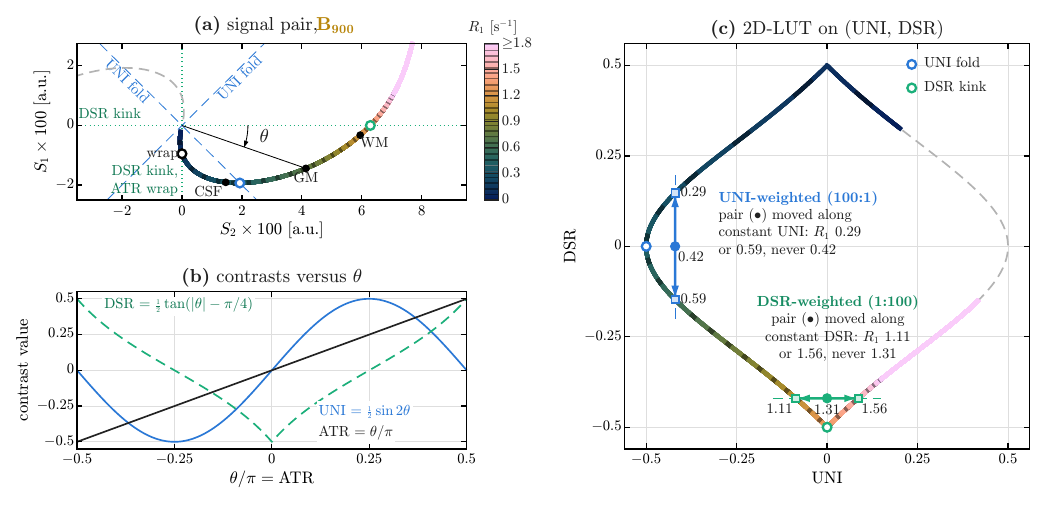}
\caption[Principle of the ATR contrast]{\legPrinciple}
\label{fig:principle}
\end{figure*}

In a voxel at position $\mathbf r$, the two complex images can be written as
$I_k(\mathbf r) = A(\mathbf r)\,e^{i\varphi(\mathbf r)} S_k\big(\Rone(\mathbf r)\big)$ ($k = 1, 2$), where $S_1$ and $S_2$
are the signed signals predicted by the Bloch equations, and the factor $A$ and phase $\varphi$, common to both images,
contain proton density, receive sensitivity and $T_2^{*}$ decay; $\mathbf r$ is omitted below. As \Rone{} increases, the point $(S_2, S_1)$
traces a curve in the plane that is fixed by the protocol (\cref{fig:principle}a). The angle of the point, taken modulo
$\pi$ because a common sign change of $S_1$ and $S_2$ leaves all three contrasts unchanged,
\begin{equation}
  \theta = \arg(S_2 + i S_1) \bmod \pi \in (-\pi/2, \pi/2],
\end{equation}
does not depend on $A$ or $\varphi$, and UNI, DSR (introduced in Ref.~\citenum{ruijters2025}) and ATR are all simple functions of it (\cref{fig:principle}b;
derivations in Appendix~\ref{app:derivation}):
\begin{align}
  \mathrm{UNI} &= \frac{\mathrm{Re}(I_1^{*} I_2)}{|I_1|^2+|I_2|^2} = \tfrac12 \sin 2\theta, \label{eq:uni}\\
  \mathrm{DSR} &= \frac{|I_1|-|I_2|}{2(|I_1|+|I_2|)} = \tfrac12 \tan\!\big(|\theta| - \tfrac{\pi}{4}\big), \label{eq:dsr}\\
  \mathrm{ATR} &= \frac{1}{2\pi}\operatorname{atan2}\!\big(2\,\mathrm{Re}(I_1^{*} I_2),\, |I_2|^2-|I_1|^2\big)
               = \frac{\theta}{\pi}. \label{eq:atr}
\end{align}
This description, which to our knowledge is new, shows that the UNI folds
and the DSR kinks arise in the contrasts themselves: $\sin 2\theta$ in UNI has a local extremum where the two
signals have equal magnitude ($S_1 = \pm S_2$; a fold), and $|\theta|$ in DSR reverses the sign of
$d\,\mathrm{DSR}/d\theta$ where one signal crosses zero ($S_1 = 0$ or $S_2 = 0$; a kink). Wherever the curve in \cref{fig:principle}a crosses
one of these lines, the UNI transfer curve folds or the DSR transfer curve has a kink, although $\theta$ keeps
changing with \Rone{}.

The ATR contrast is the angle itself, scaled to $(-\tfrac12, \tfrac12]$: $d\,\mathrm{ATR}/d\theta = 1/\pi$ is constant,
so ATR is a strictly increasing function of $\theta$ and its transfer curve has no folds or kinks. It is circular: $\pm\tfrac12$ describe
the same signal ratio ($S_2 = 0$). Without raw data, ATR can be computed from the scanner's UNI and magnitude images,
since $\mathrm{Re}(I_1^{*}I_2) = \mathrm{UNI}\,(|I_1|^2+|I_2|^2)$, provided that UNI and the two magnitude images
share one intensity scaling.

\subsection{\Rone-nulling}
At a UNI fold, $d\,\mathrm{UNI}/d\theta = 0$ (a local extremum). At a DSR kink, DSR is a continuous function of
$\theta$ that is not differentiable: its one-sided derivatives are finite and of opposite sign. In both cases noise is
rectified: values on both sides are mapped to the same side. The look-up then never assigns
\Rone{} values close to the fold or kink, and the histogram has a gap. A 2D-LUT has the same problem: UNI is computed from $\mathrm{Re}(I_1^{*}I_2)$ and DSR
from magnitudes, which respond differently to noise, so the measured pair lies off the curve, inside the corner, and the weighted
nearest-neighbour search assigns points on either side of the corner rather than the corner itself
(\cref{fig:principle}c). ATR, with its constant derivative, does not rectify noise; its only discontinuity, the
wrap at $S_2 = 0$ (from $\tfrac12$ to $-\tfrac12$), is handled by measuring distances on the circle. In
our protocols the wrap lies below \SI{\atr{wrap/max}}{\per\second}, below the CSF range. The noise of ATR is
symmetric about its noise-free value at any SNR (Appendix~\ref{app:derivation}).

\section{Methods}

\subsection{Subjects and protocols}
Three healthy male volunteers, the authors, aged 45, 54 and 60 years, were scanned at \SI{3}{\tesla}
(Magnetom Prisma Fit, Siemens Healthineers, Erlangen, Germany) with a \atr{acq/channels}-channel head coil on two days, one with three \SI{0.9}{\milli\metre} protocols and one
with three \SI{0.6}{\milli\metre} protocols. MP2RAGE was acquired with 3D fat navigators (\SI{\atr{acq/fatnav}}{\milli\metre})~\cite{gallichan2016} for
retrospective motion correction. The repetition time \TR{}, the inversion times \TI[1] and \TI[2], the readout flip angles $\alpha_1$ and $\alpha_2$ and the echo
spacing \TES{} of each protocol are listed in \cref{tab:protocols}.

A typical \Rone{} range for each tissue was extracted from the data: the ATR \Rone{} values of all voxels in the
tissue mask were pooled over subjects and protocols, and the range was taken as the interval between their
\atr{range/lowerpct} and \atr{range/upperpct} percentiles. GM and WM were the masks defined in
Section~\ref{sec:analysis}; for CSF, a stricter
threshold ($c_3>\atr{const/csfStrictThreshold}$) limited partial volume. The ranges were CSF \atr{range/CSF/p10}--\atr{range/CSF/p90}, GM
\atr{range/GM/p10}--\atr{range/GM/p90} and WM \atr{range/WM/p10}--\SI{\atr{range/WM/p90}}{\per\second} (\cref{fig:curves}). \Rone{} values between the CSF and GM ranges, referred to
as the CSF/GM boundary below, occur in partial-volume voxels at the pial surface and the ventricle walls, in thin
structures such as the septum pellucidum, and in the GM with the lowest \Rone{}.

\runin{\SI{0.9}{\milli\metre} session.} Three protocols robust to \Bone{} inhomogeneity were chosen with the closed-form
signal model~\cite{marques2010} and named A, B and C; \prot{B}{900} is LessBias~\cite{ruijters2025}. Their folds and
kinks lie within the CSF and WM ranges and at the CSF/GM boundary (\cref{tab:protocols}, \cref{fig:curves}).

\runin{\SI{0.6}{\milli\metre} session.} The folds and kinks of \prot{A}{600}, \prot{B}{600} and \prot{C}{600} lie within
the CSF and WM ranges, at the CSF/GM boundary and between the GM and WM ranges (\cref{tab:protocols}, \cref{fig:curves}).
\prot{B}{600} has no UNI fold in the brain and is therefore the only one of the six protocols compatible with the
standard UNI 1D-LUT; it is, however, clearly less robust to \Bone{} inhomogeneity: in the signal model, a \Bone{} of
\atr{const/B1Variation/1} or \atr{const/B1Variation/2} changes the \Rone{} assigned to GM by $\mp\atr{b1sens/B600/GM}\,\%$ and to WM by
$\mp\atr{b1sens/B600/WM}\,\%$, against at most \atr{b1sens/others/max}\,\% for the other five protocols (\cref{fig:curves}, dotted).

\runin{\Bone{} mapping.} For each subject, in each session, a relative \Bone{} map was acquired with the
Sa2RAGE sequence~\cite{eggenschwiler2012} (non-selective excitation, \SI{3.6}{\milli\metre} isotropic,
$\TR = \SI{2.4}{\second}$, $\TES = \SI{2.18}{\milli\second}$, acquisition duration $\TACQ = \SI{1}{min}\ \SI{53}{\second}$). \Bone{} was found by matching the Sa2RAGE UNI image to its predicted
transfer curve; the details are given in the companion paper~\cite{companion}.

\begin{table*}[t]
\centering
\caption{Protocols, named by a letter and, as a subscript, the nominal resolution in \si{\micro\metre}. Folds, kinks and wraps predicted for \Bone{} = 1 and inversion efficiency $\eta = \atr{const/eta}$ (wrap: \Rone{}
where $S_2$ changes sign). Non-selective excitation, adiabatic inversion, GRAPPA~\cite{griswold2002} \atr{acq/ses-1/grappa} (phase), no partial Fourier
in the phase direction; partial Fourier \atr{acq/ses-1/pf} in the partition direction (centre of k-space after \atr{prot/ses-1/beforeCentre} of \atr{prot/ses-1/partitions} partitions at
\SI{0.9}{\milli\metre} and \atr{prot/ses-2/beforeCentre} of \atr{prot/ses-2/partitions} at \SI{0.6}{\milli\metre}); matrix
$\atr{prot/ses-1/matrix}$ and $\atr{prot/ses-2/matrix}$, field of view $\atr{acq/ses-1/fov}$ and
$\atr{acq/ses-2/fov}$\,\si{\milli\metre}, acquisition duration \TACQ{} \atr{acq/ses-1/scantime} and \atr{acq/ses-2/scantime} at \SI{0.9}{\milli\metre}
and \SI{0.6}{\milli\metre}. Symbols: \TR, repetition time; \TI[1], \TI[2], inversion times; $\alpha_1$, $\alpha_2$, readout flip angles;
\TES, echo spacing. Abbreviations: ATR, arctan-ratio; DSR, difference-sum ratio; UNI, unified image.}
\label{tab:protocols}
\small\setlength{\tabcolsep}{4.5pt}
\begin{tabular}{lcccccccc}
\toprule
Protocol & \TR & \TI[1]/\TI[2] & $\alpha_1$/$\alpha_2$ & \TES & Partial Fourier & UNI fold & DSR kink & ATR wrap \\
 & [s] & [ms] & [$^\circ$] & [ms] & (partition) & [\si{\per\second}] & [\si{\per\second}] & [\si{\per\second}] \\
\midrule
\prot{A}{900} & 5 & 1080/2470 & 4/2 & 7.26 & 6/8 & 0.32, 1.15 & 0.55 & --- \\
\prot{B}{900} & 5 & 500/1900 & 3/5 & 7.26 & 6/8 & 0.42 & 0.11, 1.31 & 0.11 \\
\prot{C}{900} & 5 & 370/1650 & 4/7 & 7.26 & 6/8 & 0.53 & 0.13, 1.73 & 0.13 \\
\midrule
\prot{A}{600} & 6 & 1100/4450 & 6/3 & 8.3 & 6/8 & 0.07, 1.30 & 0.47 & --- \\
\prot{B}{600} & 6 & 552/4450 & 6/4 & 8.3 & 6/8 & --- & 0.95 & --- \\
\prot{C}{600} & 6 & 552/2190 & 3/5 & 8.3 & 6/8 & 0.37 & 0.08, 1.17 & 0.08 \\
\bottomrule
\end{tabular}
\end{table*}

\subsection{Reconstruction and \Rone{} estimation}\label{sec:recon}
Raw data were reconstructed with the retroMoCoBox~\cite{gallichan2016} and a
complex coil combination with the same weights for $I_1$ and $I_2$ (computed from a low-resolution $I_2$), so that their
relative phase is preserved. Transfer curves were computed with the closed-form
signal model~\cite{marques2010} for \Rone{} from \atr{const/lutR1Range/1} to \SI{\atr{const/lutR1Range/2}}{\per\second}, \Bone{} = 1 and inversion efficiency
$\eta = \atr{const/eta}$, and \Rone{} was estimated with four look-ups: (i) UNI 1D-LUT on the monotonic branch containing
\SI{\atr{const/uniBranchR1}}{\per\second}; (ii) UNI-weighted and (iii) DSR-weighted 2D-LUTs on (UNI, DSR), weights \atr{const/lutWeights/uniWeighted/1}:\atr{const/lutWeights/uniWeighted/2} and
\atr{const/lutWeights/dsrWeighted/1}:\atr{const/lutWeights/dsrWeighted/2}, nearest neighbour on a \SI{\atr{const/lutR1Step}}{\per\second} grid; and (iv) ATR 1D-LUT, a circular
look-up on the monotonic segment of the ATR curve.

In addition, ATR \Rone{} was computed with the measured \Bone{} and an
\Rone-dependent effective inversion efficiency, $\eta(\Rone)$, linear in \Rone{}, which is introduced and validated
in the companion paper~\cite{companion}. At \SI{0.9}{\milli\metre}, $\eta(\Rone)$ was fitted on the two other
subjects; at \SI{0.6}{\milli\metre}, the line fitted at \SI{0.9}{\milli\metre} was applied unchanged.

\subsection{Analysis}\label{sec:analysis}
Tissue was segmented with SPM25 (25.01.02)~\cite{ashburner2005} on the \Bone{}-corrected ATR \Rone{} map ($\eta = \atr{const/eta}$), which gives per voxel the
posterior probabilities $c_1$, $c_2$ and $c_3$ of GM, WM and CSF. The brain mask was $c_1+c_2+c_3>\atr{const/brainThreshold}$, and GM, WM and
CSF were $c_1>\atr{const/tissueThreshold}$, $c_2>\atr{const/tissueThreshold}$ and $c_3>\atr{const/tissueThreshold}$. For each predicted UNI fold and DSR kink between
\atr{const/foldRange/1} and \SI{\atr{const/foldRange/2}}{\per\second}, the nulling ratio was the histogram density within $\pm\SI{\atr{const/nulling/window}}{\per\second}$ of the
fold or kink divided by the mean density \atr{const/nulling/neighbourhood/1}--\SI{\atr{const/nulling/neighbourhood/2}}{\per\second} on either side (1: no gap; 0: empty), with histograms
pooled over subjects. Agreement between protocols was measured as the standard deviation (SD) of the GM and WM
medians across the three protocols of a day. For comparison at equal noise, the \SI{0.6}{\milli\metre} maps were also filtered with an
edge-preserving non-local-means filter~\cite{buades2005} (patch $3^3$, search $5^3$), whose strength was chosen per
series such that the robust SD of the ATR \Rone{} in the WM core ($c_2>\atr{const/nlmWMCoreThreshold}$) equalled the mean of the three
\SI{0.9}{\milli\metre} protocols of the same subject.

\section{Results}

\begin{figure*}[t]
\centering
\includegraphics[width=\textwidth]{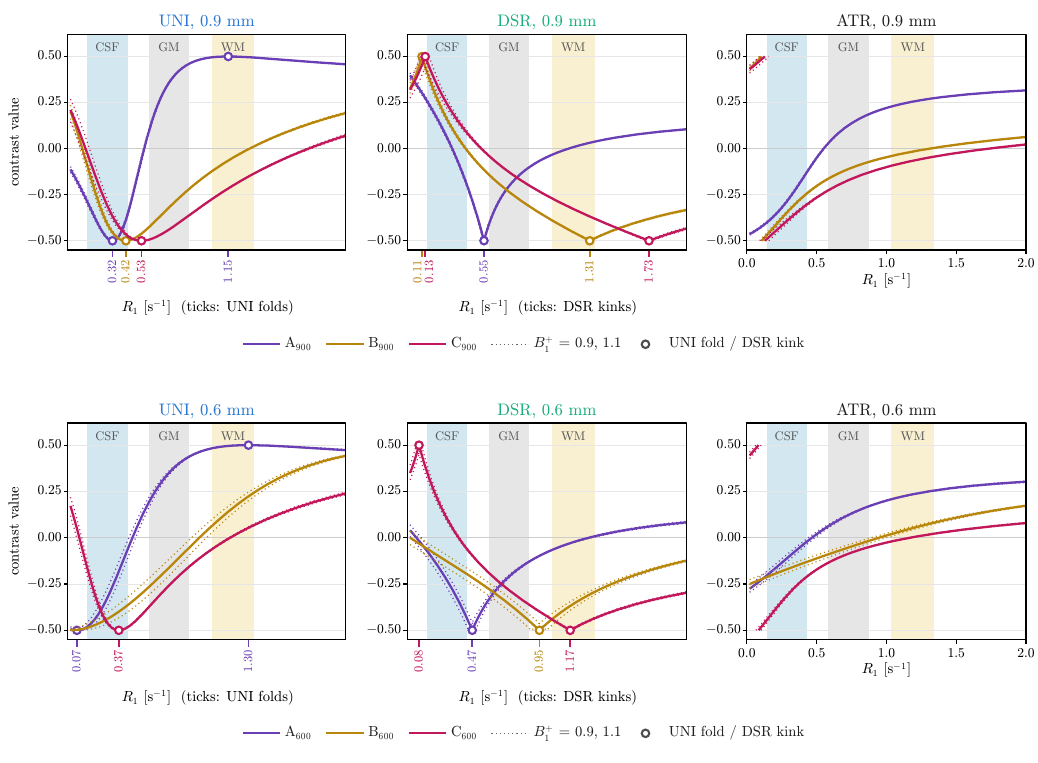}
\caption[Transfer curves]{\legCurves}
\label{fig:curves}
\end{figure*}

The transfer curves (\cref{fig:curves}) place \atr{folds/countword} UNI folds and DSR kinks between \atr{const/foldRange/1} and
\SI{\atr{const/foldRange/2}}{\per\second}: \atr{folds/inWMword} within the WM range, \atr{folds/inCSFword} within the CSF range, \atr{folds/CSFGMword} at the CSF/GM boundary
and \atr{folds/GMWMword} between the GM and WM ranges. Of the voxels within \SI{\atr{const/boundary/halfWidth}}{\per\second} of the \atr{boundary/countword} positions at the
CSF/GM boundary, \atr{boundary/mixed/min}--\atr{boundary/mixed/max}\,\% were mixtures of GM and CSF ($c_1$ and
$c_3>\atr{const/boundary/mixThreshold}$), most of the others pure GM or CSF, and none was WM ($c_2>\atr{const/boundary/wmThreshold}$).

\begin{figure*}[p]
\centering
\includegraphics[width=\textwidth]{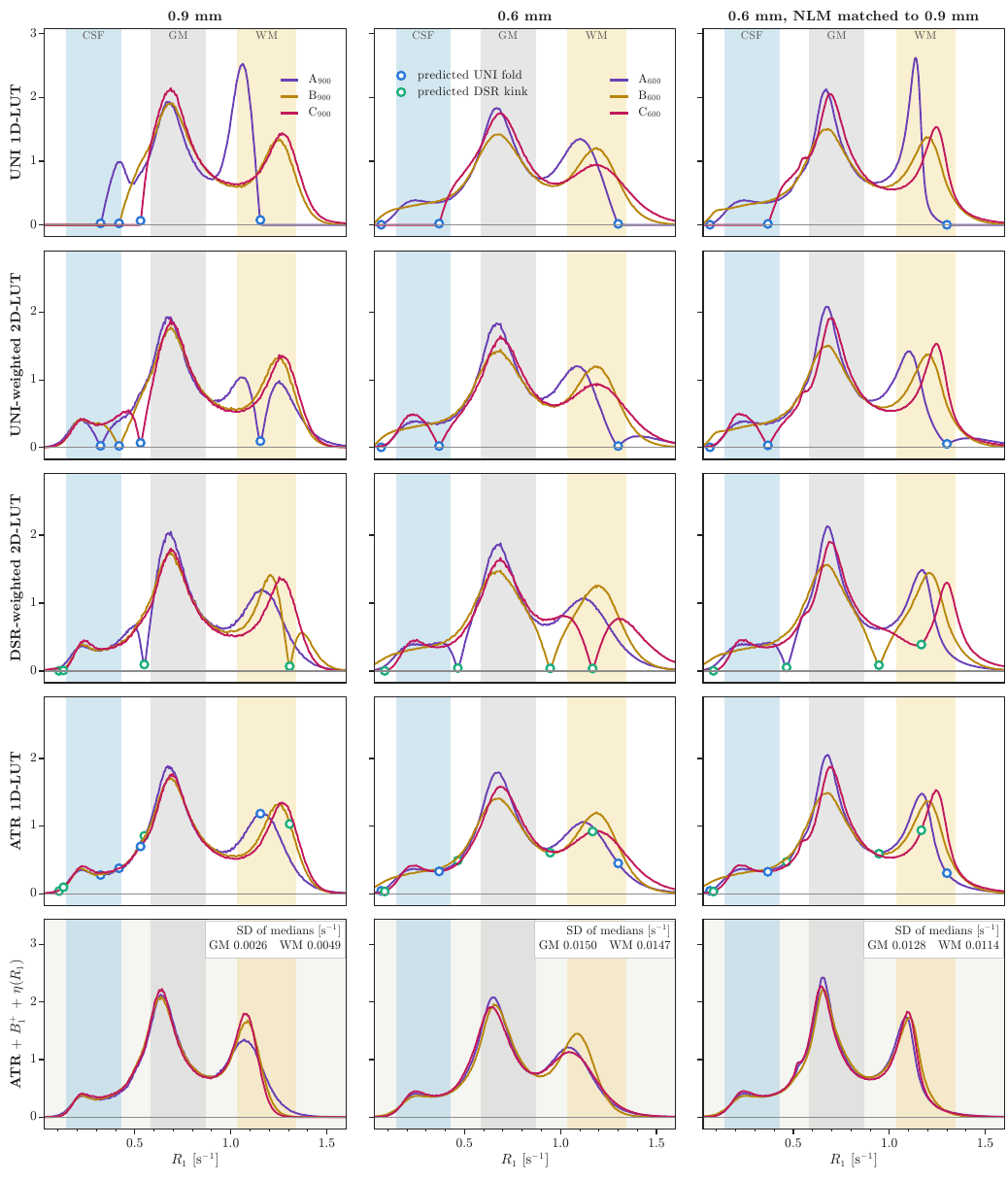}
\caption[R1 histograms]{\legHist}
\label{fig:hist}
\end{figure*}

The histograms (\cref{fig:hist} for subject \atr{fig3/main/subject}; Supporting Information Figs.~\ref{fig:histS1}
and~\ref{fig:histS3} for subjects \atr{fig3/si1/subject} and \atr{fig3/si2/subject}) have gaps at the predicted positions (Supporting Information Table~\ref{tab:nulling}).
At the UNI folds, the density of the UNI 1D-LUT and the UNI-weighted 2D-LUT fell to \atr{nulling/foldkink/min}--\atr{nulling/foldkink/max}\,\% of the
neighbouring density, and at the DSR kinks the density of the DSR-weighted 2D-LUT fell to \atr{nulling/dsrkink/min}--\atr{nulling/dsrkink/max}\,\%, at both
resolutions. The ATR histograms kept \atr{nulling/atr/min}--\atr{nulling/atr/max}\,\% of the neighbouring density (above 100\,\%: locally
higher density) at all \atr{nulling/countword} positions between
\atr{const/foldRange/1} and \SI{\atr{const/foldRange/2}}{\per\second}, the \Rone{} range of brain tissue and CSF. Because the UNI 1D-LUT uses the branch above the fold, it assigned no \Rone{}
below the fold of \prot{B}{900}, \prot{C}{900} and \prot{C}{600}.

\Cref{fig:scatter} shows where and how the look-ups fail, for \prot{A}{900} in subject \atr{fig4/subject}, the subject with the least head
motion. With the UNI 1D-LUT, the whole-brain median \Rone{} of CSF and WM was \SI{\atr{fig4/csf/UNI1D}}{\per\second}
and \SI{\atr{fig4/wm/UNI1D}}{\per\second}, against \atr{fig4/csf/ATR1D} and \SI{\atr{fig4/wm/ATR1D}}{\per\second} with ATR. With the
UNI-weighted 2D-LUT, \atr{fig4/uniw2d/wm_frac_gt005}\,\% of WM voxels differed from ATR by more than
\SI{\atr{const/r1DiffThreshold}}{\per\second}. The DSR-weighted 2D-LUT gave salt-and-pepper errors in the septum pellucidum, whose \Rone{} lies
at the DSR kink. The ATR maps showed none of these errors.

\begin{figure*}[p]
\centering
\includegraphics[width=\textwidth]{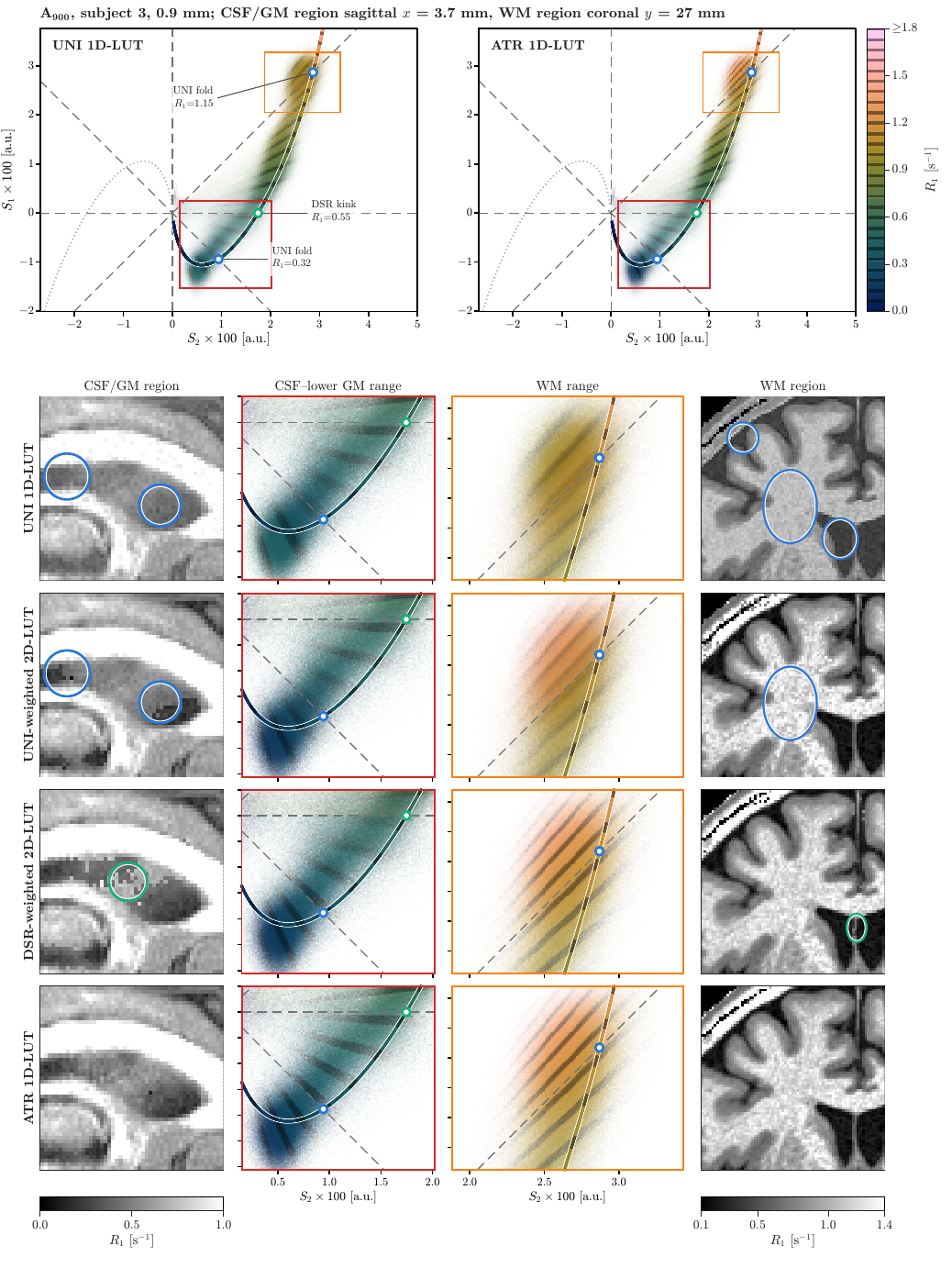}
\caption[Where and how the look-ups fail]{Where and how the look-ups fail (caption on the next page).}
\label{fig:scatter}
\end{figure*}
\begin{figure*}[t]
\ContinuedFloat
\caption*{\textbf{Fig.~\ref{fig:scatter} (continued).} \legScatter}
\end{figure*}

When a UNI fold lies within the \Rone{} range of a tissue, the UNI-based look-ups shift the median \Rone{} of that tissue (Supporting Information
Table~\ref{tab:medians}). The UNI 1D-LUT truncated the WM distribution of \prot{A}{900} at its upper fold, giving
WM medians of \atr{med/A900/WM/UNI1D/min}--\SI{\atr{med/A900/WM/UNI1D/max}}{\per\second} against \atr{med/A900/WM/ATR/min}--\SI{\atr{med/A900/WM/ATR/max}}{\per\second} with ATR, and that of \prot{A}{600} (\atr{med/A600/WM/UNI1D/min}--\SI{\atr{med/A600/WM/UNI1D/max}}{\per\second} against \atr{med/A600/WM/ATR/min}--\SI{\atr{med/A600/WM/ATR/max}}{\per\second}). Without a UNI fold within the GM or WM range,
the UNI 1D-LUT and ATR agreed within \SI{\atr{med/uni_vs_atr/maxdiff}}{\per\second}. Even with ATR, the protocols differed systematically:
the cross-protocol SD of the WM median was \atr{sd/WM/ATR/min}--\SI{\atr{sd/WM/ATR/max}}{\per\second} with \Bone{} = 1 and
$\eta = \atr{const/eta}$. With the measured \Bone{} and the effective inversion efficiency $\eta(\Rone)$ of the companion
paper~\cite{companion}, it fell to \atr{sd/WM/ATRcorr/ses-1/min}--\SI{\atr{sd/WM/ATRcorr/ses-1/max}}{\per\second} at
\SI{0.9}{\milli\metre} and \atr{sd/WM/ATRcorr/ses-2/min}--\SI{\atr{sd/WM/ATRcorr/ses-2/max}}{\per\second} at \SI{0.6}{\milli\metre} (GM: \atr{sd/GM/ATRcorr/ses-1/min}--\atr{sd/GM/ATRcorr/ses-1/max} and \atr{sd/GM/ATRcorr/ses-2/min}--\SI{\atr{sd/GM/ATRcorr/ses-2/max}}{\per\second}; \cref{fig:hist}, row 5).

\section{Discussion}

The ATR contrast removes \Rone-nulling: the UNI- and DSR-based histograms had gaps at the predicted positions at both
resolutions, whereas the ATR histograms had no gap at any of the \atr{nulling/countword} positions within the \Rone{} range of brain
tissue and CSF. The folds and kinks are a
property of the contrasts, not of the signals, and the information needed to avoid them is already in the two inversion
images.

This removes an important constraint on protocol design. Until now, the folds of the UNI transfer curve (and, with a 2D-LUT, the kinks of the DSR transfer curve) had to lie
at \Rone{} values outside the ranges of the tissues of interest. With ATR, the signal ratio $S_1/S_2$ only has to be a strictly monotonic
function of \Rone{} over the tissue range, with a slope of $\theta(\Rone)$ that is large compared with the noise in $\theta$. \prot{A}{900} and \prot{A}{600}, with UNI folds within the WM range, would be unusable with UNI; with ATR
they give continuous maps. We expect the gaps to widen as SNR falls, for example
at higher resolution, because their width is set by the noise in $\theta$ relative to the slope of $\theta(\Rone)$ at the
fold or kink.

Protocols that differ in their sensitivity to the inversion efficiency also make the remaining cross-protocol
differences measurable; with $\eta(\Rone)$ of the companion paper~\cite{companion} they fell several-fold
(\cref{fig:hist}, row 5), but the present conclusions do not depend on this model.

\paragraph{Limitations.} We studied three subjects and six protocols. The transfer curves for the nulling analysis
assumed \Bone{} = 1 and $\eta = \atr{const/eta}$; this shifts the predicted positions of the folds and kinks slightly,
but not the existence of the gaps, which arise in the contrast. Partial volume was not
modelled. Like any estimate of the signal ratio, ATR is noisiest where the
signal magnitude is small, as in CSF.

\section{Conclusion}
The MP2RAGE contrasts UNI (unified image) and DSR (difference-sum ratio), matched to a transfer curve to estimate
\Rone{}, are functions of a single angle between the two inversion images,
and their transfer curves have folds (UNI) and kinks (DSR) at which noise is rectified, so that \Rone{} values near them
are never assigned (\Rone-nulling). The arctan-ratio (ATR) contrast is this angle itself and has neither folds nor
kinks. In vivo at \SI{0.9}{\milli\metre} and \SI{0.6}{\milli\metre}, ATR gave \Rone{} histograms without nulling gaps
and continuous \Rone{} maps, including for protocols whose UNI fold lies within the white-matter \Rone{} range.
Protocols can therefore be chosen without the constraint that folds and kinks must lie outside the tissue \Rone{}
ranges, and ATR can be computed from the scanner's UNI and magnitude images.

\section*{Acknowledgements}
Under Danish law, method-development studies in healthy volunteers do not constitute health research requiring
approval by a research ethics committee; all volunteers (the authors) gave informed consent.

\sloppy Claude Code with Claude Opus 5.5 (Anthropic) was used for assistance with developing the angle representation and the
arctan-ratio contrast, with implementing the analysis and figure code, tests and documentation, with translating the
authors' text and instructions in Danish into English, and with language editing, following the principles of the
Frame--Explore--Refine--Commit (FERC) framework~\cite{sherson2026ferc}. The authors designed the experiments and the
analysis, derived and verified the result (Appendix~\ref{app:derivation}), reviewed all code and text, and take full
responsibility for the content. All figures were computed from the authors' own measurements with the published code;
no generative AI was used to generate or enhance images or data.\par\fussy

\section*{Funding}
MSV was funded by the Lundbeck Foundation.

\section*{Data and code availability}
The reconstructed complex MP2RAGE and Sa2RAGE images of the three participants (BIDS format), with the derived \Rone{}, \Bone{} and segmentation maps, are available on OpenNeuro under a CC0 licence (ds009211, version 1.1.0, doi:\href{https://doi.org/10.18112/openneuro.ds009211.v1.1.0}{\nolinkurl{10.18112/openneuro.ds009211.v1.1.0}}); the participants consented to sharing the images without defacing. The code that reproduces all numbers, tables and figures of this paper from these data is available at \url{https://github.com/torbenelund/atr-note-code} (MIT licence; archived version used here: doi:\href{https://doi.org/10.5281/zenodo.25384003}{\nolinkurl{10.5281/zenodo.25384003}}). A toolbox for computing ATR and \Rone{} from MP2RAGE data, including from the scanner's UNI and magnitude images, is available at \url{https://github.com/torbenelund/atr-toolbox} (version 2.0.0, doi:\href{https://doi.org/10.5281/zenodo.25383848}{\nolinkurl{10.5281/zenodo.25383848}}).

\sloppy  %
\appendix
\refstepcounter{section}\label{app:derivation}
\setcounter{equation}{0}\renewcommand{\theequation}{A\arabic{equation}}\renewcommand{\theHequation}{A\arabic{equation}}
\section*{Appendix A: Derivation of \cref{eq:uni,eq:dsr,eq:atr}}

\paragraph{Signal model and polar form.}
With $I_k = A\,e^{i\varphi} S_k$ (noise-free, common factor $A>0$ and common phase $\varphi$),
\begin{equation}\label{eq:app-products}
  \begin{gathered}
  I_1^{*} I_2 = A^2 S_1 S_2,\\ |I_k| = A\,|S_k|,\\ |I_k|^2 = A^2 S_k^2 .
  \end{gathered}
\end{equation}
Every contrast below depends on the images only through $\mathrm{Re}(I_1^*I_2)$ and $|I_k|$, which do not depend on
$\varphi$, and is a ratio of positively homogeneous functions of equal degree, so $A$ cancels as well.
All three contrasts are invariant under $(S_1,S_2)\mapsto(-S_1,-S_2)$. Let $r=\sqrt{S_1^2+S_2^2}>0$ and write
\begin{equation}\label{eq:app-polar}
  \begin{gathered}
  S_2 = \varepsilon r\cos\theta,\\ S_1=\varepsilon r\sin\theta,\\ \varepsilon=\pm1,\quad \theta\in(-\pi/2,\pi/2],
  \end{gathered}
\end{equation}
so that $\tan\theta=S_1/S_2$ and $\cos\theta\ge0$. Every expression below is quadratic in $(S_1,S_2)$ or uses $|S_k|$,
so $\varepsilon$ drops out; the end points $\pm\pi/2$ both correspond to $S_2=0$, so $\theta$ lives on a circle of circumference $\pi$.
Combining \cref{eq:app-products,eq:app-polar} gives three building blocks:
\begin{align}
  \mathrm{Re}\big(I_1^{*} I_2\big) &= A^2 r^2 \sin\theta\cos\theta = \tfrac12 A^2 r^2 \sin 2\theta, \label{eq:app-prod}\\
  |I_1|^2 + |I_2|^2 &= A^2 r^2, \label{eq:app-sum}\\
  |I_2|^2 - |I_1|^2 &= A^2 r^2\big(\cos^2\theta - \sin^2\theta\big) = A^2 r^2 \cos 2\theta. \label{eq:app-diff}
\end{align}

\paragraph{UNI (\cref{eq:uni}).}
Dividing \cref{eq:app-prod} by \cref{eq:app-sum},
\begin{equation}
  \mathrm{UNI} = \frac{\tfrac12 A^2 r^2 \sin 2\theta}{A^2 r^2} = \tfrac12\sin 2\theta .
\end{equation}
Hence $|\mathrm{UNI}|\le\tfrac12$, and $d\,\mathrm{UNI}/d\theta = \cos 2\theta$ vanishes at $\theta=\pm\pi/4$,
that is, at $S_1=\pm S_2$, where UNI has a smooth extremum (a fold).

\paragraph{DSR (\cref{eq:dsr}).}
By \cref{eq:app-products}, $\mathrm{DSR} = (|S_1|-|S_2|)/\big(2(|S_1|+|S_2|)\big)$. On the chosen interval,
$|S_1| = r\sin a$ and $|S_2| = r\cos a$ with $a = |\theta|\in[0,\pi/2]$, so
\begin{equation}\label{eq:app-dsr-step}
  \mathrm{DSR} = \frac12\,\frac{\sin a - \cos a}{\sin a + \cos a}.
\end{equation}
The addition formulas at $b=\pi/4$, where $\sin b = \cos b = 1/\sqrt2$, give
\begin{equation}
  \begin{gathered}
  \sin a - \cos a = \sqrt2\,\sin\!\big(a-\tfrac{\pi}{4}\big),\\
  \sin a + \cos a = \sqrt2\,\cos\!\big(a-\tfrac{\pi}{4}\big).
  \end{gathered}
\end{equation}
Substituting into \cref{eq:app-dsr-step}, the factors $\sqrt2$ cancel and
\begin{equation}
  \mathrm{DSR} = \tfrac12\tan\!\big(a-\tfrac{\pi}{4}\big) = \tfrac12\tan\!\big(|\theta|-\tfrac{\pi}{4}\big).
\end{equation}
The tangent is well defined on the whole interval, including $S_2 = 0$, because $a-\pi/4\in[-\pi/4,\pi/4]$
and hence $\cos(a-\pi/4)\ge 1/\sqrt2$. Thus $\mathrm{DSR}\in[-\tfrac12,\tfrac12]$, with the minimum at
$\theta=0$ ($S_1=0$) and the maximum at $\theta=\pm\pi/2$ ($S_2=0$). The derivative,
$d\,\mathrm{DSR}/d\theta = \operatorname{sign}(\theta)/\big(2\cos^2(|\theta|-\pi/4)\big)$, is bounded away from
zero, and its one-sided limits at both points (at $\pm\pi/2$ read on the circle) have opposite signs, so DSR has two
kinks.

\paragraph{ATR (\cref{eq:atr}).}
$\operatorname{atan2}(y,x)\in(-\pi,\pi]$ is the unique angle $\psi$ with $x=\lambda\cos\psi$, $y=\lambda\sin\psi$
for some $\lambda>0$. By \cref{eq:app-prod,eq:app-diff}, the arguments of \cref{eq:atr} are
\begin{equation}
  \begin{gathered}
  y = 2\,\mathrm{Re}\big(I_1^{*}I_2\big) = A^2 r^2\sin 2\theta,\\ x = |I_2|^2-|I_1|^2 = A^2 r^2\cos 2\theta,
  \end{gathered}
\end{equation}
with $\lambda = A^2r^2>0$. Since $2\theta\in(-\pi,\pi]$, $\operatorname{atan2}(y,x)=2\theta$ and
\begin{equation}
  \mathrm{ATR} = \frac{\theta}{\pi}\in\big(-\tfrac12,\tfrac12\big] .
\end{equation}
Unlike $\arctan(S_1/S_2)/\pi$, the double-angle form is defined at $S_2=0$ and needs no division; unlike
$\operatorname{atan2}(S_1,S_2)/\pi$, it is invariant under the common sign change $(S_1,S_2)\mapsto(-S_1,-S_2)$.

\paragraph{Noise.}
With independent complex Gaussian noise of variance $\sigma^2$ per real component, $I_k = \mu_k + n_k$,
\begin{equation}
  \begin{gathered}
  \mathrm{E}\big[I_1^{*}I_2\big] = \mu_1^{*}\mu_2,\\
  \mathrm{E}\big[|I_k|^2\big] = |\mu_k|^2 + 2\sigma^2 ,
  \end{gathered}
\end{equation}
so both arguments of the $\operatorname{atan2}$ are unbiased (unlike the denominator of UNI and the magnitudes in
DSR, which are Rayleigh distributed at $S_k=0$~\cite{gudbjartsson1995}). This alone does not make the nonlinear $\operatorname{atan2}$ unbiased,
but the double angle factorises: with $P_\pm = I_2 \pm iI_1$,
\begin{equation}
  \begin{gathered}
  |I_2|^2-|I_1|^2 + 2i\,\mathrm{Re}(I_1^*I_2) = P_-^{*}P_+,
  \\ \text{so}\quad  2\theta = \arg P_+ - \arg P_- .
  \end{gathered}
\end{equation}
The noise terms $n_2 \pm i n_1$ are uncorrelated and circular, hence independent, and the phase error of each $P_\pm$ has
a density symmetric about zero~\cite{gudbjartsson1995}, so the noise of ATR is symmetric about $2\theta$ at any SNR and not rectified; to
first order, $\operatorname{Var}(\delta\theta)=\sigma^2/(A^2r^2)$, independent of $\theta$. This assumes independent noise of equal
variance in both images and a common $A$ and $\varphi$, which the complex coil combination with shared weights
(Section~\ref{sec:recon}) provides.

\section*{Abbreviations, constants and symbols}
\small
\begingroup\setlength{\parindent}{0pt}\setlength{\parskip}{0pt}
\newcommand\abbreviationrow[2]{\hangindent=0.28\columnwidth\hangafter=1\sbox0{#1}%
\ifdim\wd0>0.26\columnwidth\usebox0\quad\else\makebox[0.28\columnwidth][l]{\usebox0}\fi#2\par}
\textbf{Abbreviations}\par\nopagebreak
\abbreviationrow{ATR}{arctan-ratio}
\abbreviationrow{CSF}{cerebrospinal fluid}
\abbreviationrow{DSR}{difference-sum ratio}
\abbreviationrow{FatNav}{3D fat navigator}
\abbreviationrow{GM}{grey matter}
\abbreviationrow{GRAPPA}{generalised autocalibrating partially parallel acquisitions}
\abbreviationrow{LUT}{look-up table (1D-LUT, 2D-LUT: one- and two-dimensional)}
\abbreviationrow{MP2RAGE}{magnetisation-prepared two rapid gradient echoes}
\abbreviationrow{NLM}{non-local means}
\abbreviationrow{Sa2RAGE}{saturation-prepared with two rapid gradient echoes}
\abbreviationrow{SD}{standard deviation}
\abbreviationrow{SNR}{signal-to-noise ratio}
\abbreviationrow{SPM}{Statistical Parametric Mapping}
\abbreviationrow{UNI}{unified image}
\abbreviationrow{WM}{white matter}
\vspace{6pt}
\textbf{Constants and parameters}\par\nopagebreak
\abbreviationrow{$\eta$}{inversion efficiency}
\abbreviationrow{$\eta(\Rone)$}{\Rone-dependent effective inversion efficiency (companion paper)}
\abbreviationrow{$\alpha_1$, $\alpha_2$}{flip angles of the two readout trains}
\abbreviationrow{\TI[1], \TI[2]}{inversion times of the two readout trains}
\abbreviationrow{\TR}{repetition time}
\abbreviationrow{\TES}{echo spacing}
\abbreviationrow{\TACQ}{acquisition duration}
\vspace{6pt}
\textbf{Symbols}\par\nopagebreak
\abbreviationrow{$\Rone$}{longitudinal relaxation rate}
\abbreviationrow{$T_2^{*}$}{effective transverse relaxation time}
\abbreviationrow{$\Bone$}{relative transmit field (actual/nominal flip angle; 1 when nominal)}
\abbreviationrow{$I_1$, $I_2$}{complex images of the first and second inversion}
\abbreviationrow{$S_1$, $S_2$}{signed signals predicted by the Bloch equations}
\abbreviationrow{$A$, $\varphi$}{factor and phase common to both images}
\abbreviationrow{$\mathbf r$}{voxel position}
\abbreviationrow{$\theta$}{angle of the signal pair, $\theta=\arg(S_2+iS_1)\bmod\pi\in(-\pi/2,\pi/2]$}
\abbreviationrow{$\varepsilon$}{common sign of the signal pair, $\pm1$ (Appendix A)}
\abbreviationrow{$P_\pm$}{$I_2\pm iI_1$ (Appendix A)}
\abbreviationrow{$r$}{magnitude of the signal pair, $r=\sqrt{S_1^2+S_2^2}$}
\abbreviationrow{$a$}{$|\theta|$ (Appendix A)}
\abbreviationrow{$x$, $y$, $\psi$, $\lambda$}{arguments, angle and scale of $\operatorname{atan2}$ (Appendix A)}
\abbreviationrow{$c_1$, $c_2$, $c_3$}{posterior probabilities of GM, WM and CSF from the SPM segmentation}
\abbreviationrow{$\sigma^2$}{noise variance per real component}
\abbreviationrow{$\mu_k$, $n_k$}{noise-free signal and noise of image $k$}
\endgroup
\normalsize

\setcounter{figure}{0}\setcounter{table}{0}
\renewcommand{\thefigure}{S\arabic{figure}}\renewcommand{\thetable}{S\arabic{table}}\renewcommand{\theHfigure}{S\arabic{figure}}\renewcommand{\theHtable}{S\arabic{table}}
\twocolumn[{\section*{Supporting Information}
\noindent\begin{minipage}{\textwidth}
\centering
\captionof{table}{Nulling ratio (histogram density at the UNI fold or DSR kink relative to its neighbourhood; 1 = no gap), brain mask,
pooled over three subjects; \Bone{} = 1, inversion efficiency $\eta = 0.96$. UNI-w and DSR-w 2D: UNI- and DSR-weighted 2D-LUT. Abbreviations: ATR, arctan-ratio; DSR, difference-sum ratio; LUT, look-up table; UNI, unified image.}
\label{tab:nulling}
\begin{tabular}{llcccc}
\toprule
Protocol & Position [\si{\per\second}] & UNI 1D & UNI-w 2D & DSR-w 2D & ATR \\
\midrule
\prot{A}{900} & UNI fold 0.322 & 0.07 & 0.08 & 0.94 & 0.94 \\
\prot{A}{900} & UNI fold 1.154 & 0.08 & 0.12 & 1.05 & 1.05 \\
\prot{A}{900} & DSR kink 0.550 & 0.94 & 0.95 & 0.08 & 0.95 \\
\prot{B}{900} & UNI fold 0.419 & 0.10 & 0.08 & 0.98 & 0.97 \\
\prot{B}{900} & DSR kink 1.307 & 1.03 & 1.03 & 0.08 & 1.03 \\
\prot{C}{900} & UNI fold 0.530 & 0.08 & 0.09 & 0.98 & 0.99 \\
\midrule
\prot{A}{600} & UNI fold 1.300 & 0.07 & 0.13 & 0.96 & 0.96 \\
\prot{A}{600} & DSR kink 0.465 & 0.97 & 0.98 & 0.08 & 0.98 \\
\prot{B}{600} & DSR kink 0.946 & 0.97 & 0.97 & 0.08 & 0.97 \\
\prot{C}{600} & UNI fold 0.368 & 0.09 & 0.08 & 0.97 & 0.96 \\
\prot{C}{600} & DSR kink 1.167 & 1.02 & 1.01 & 0.07 & 1.02 \\
\bottomrule
\end{tabular}
\end{minipage}\par
\bigskip
\noindent\begin{minipage}{\textwidth}
\centering
\captionof{table}{Median \Rone{} [\si{\per\second}] in GM ($c_1>0.9$) and WM ($c_2>0.9$): UNI 1D-LUT and ATR (\Bone{} = 1,
$\eta = 0.96$), and ATR with the measured \Bone{} and $\eta(\Rone)$~\cite{companion} (ATR$^{*}$). Abbreviations: ATR, arctan-ratio; GM, grey matter; LUT, look-up table; UNI, unified image; WM, white matter.}
\label{tab:medians}
\small
\begin{tabular}{llcccccc}
\toprule
 & & \multicolumn{3}{c}{GM} & \multicolumn{3}{c}{WM} \\
\cmidrule(lr){3-5}\cmidrule(lr){6-8}
Subject & Protocol & UNI 1D & ATR & ATR$^{*}$ & UNI 1D & ATR & ATR$^{*}$ \\
\midrule
1 & \prot{A}{900} & 0.684 & 0.687 & 0.649 & 1.051 & 1.110 & 1.022 \\
 & \prot{B}{900} & 0.702 & 0.700 & 0.647 & 1.169 & 1.169 & 1.019 \\
 & \prot{C}{900} & 0.702 & 0.696 & 0.641 & 1.182 & 1.181 & 1.011 \\
 & \prot{A}{600} & 0.679 & 0.683 & 0.656 & 1.062 & 1.093 & 1.020 \\
 & \prot{B}{600} & 0.708 & 0.706 & 0.675 & 1.157 & 1.159 & 1.047 \\
 & \prot{C}{600} & 0.697 & 0.693 & 0.642 & 1.159 & 1.159 & 1.022 \\
2 & \prot{A}{900} & 0.700 & 0.704 & 0.663 & 1.054 & 1.171 & 1.077 \\
 & \prot{B}{900} & 0.722 & 0.718 & 0.660 & 1.238 & 1.238 & 1.076 \\
 & \prot{C}{900} & 0.726 & 0.720 & 0.658 & 1.258 & 1.257 & 1.068 \\
 & \prot{A}{600} & 0.681 & 0.685 & 0.662 & 1.093 & 1.139 & 1.059 \\
 & \prot{B}{600} & 0.699 & 0.697 & 0.678 & 1.193 & 1.195 & 1.088 \\
 & \prot{C}{600} & 0.704 & 0.700 & 0.648 & 1.210 & 1.211 & 1.068 \\
3 & \prot{A}{900} & 0.740 & 0.744 & 0.697 & 1.066 & 1.181 & 1.084 \\
 & \prot{B}{900} & 0.770 & 0.768 & 0.698 & 1.245 & 1.245 & 1.077 \\
 & \prot{C}{900} & 0.771 & 0.767 & 0.693 & 1.265 & 1.264 & 1.069 \\
 & \prot{A}{600} & 0.723 & 0.726 & 0.696 & 1.116 & 1.152 & 1.072 \\
 & \prot{B}{600} & 0.748 & 0.747 & 0.714 & 1.209 & 1.210 & 1.096 \\
 & \prot{C}{600} & 0.752 & 0.750 & 0.690 & 1.221 & 1.221 & 1.075 \\
\bottomrule
\end{tabular}
\end{minipage}\par
\bigskip}]

\begin{figure*}[p]
\centering
\includegraphics[width=\textwidth]{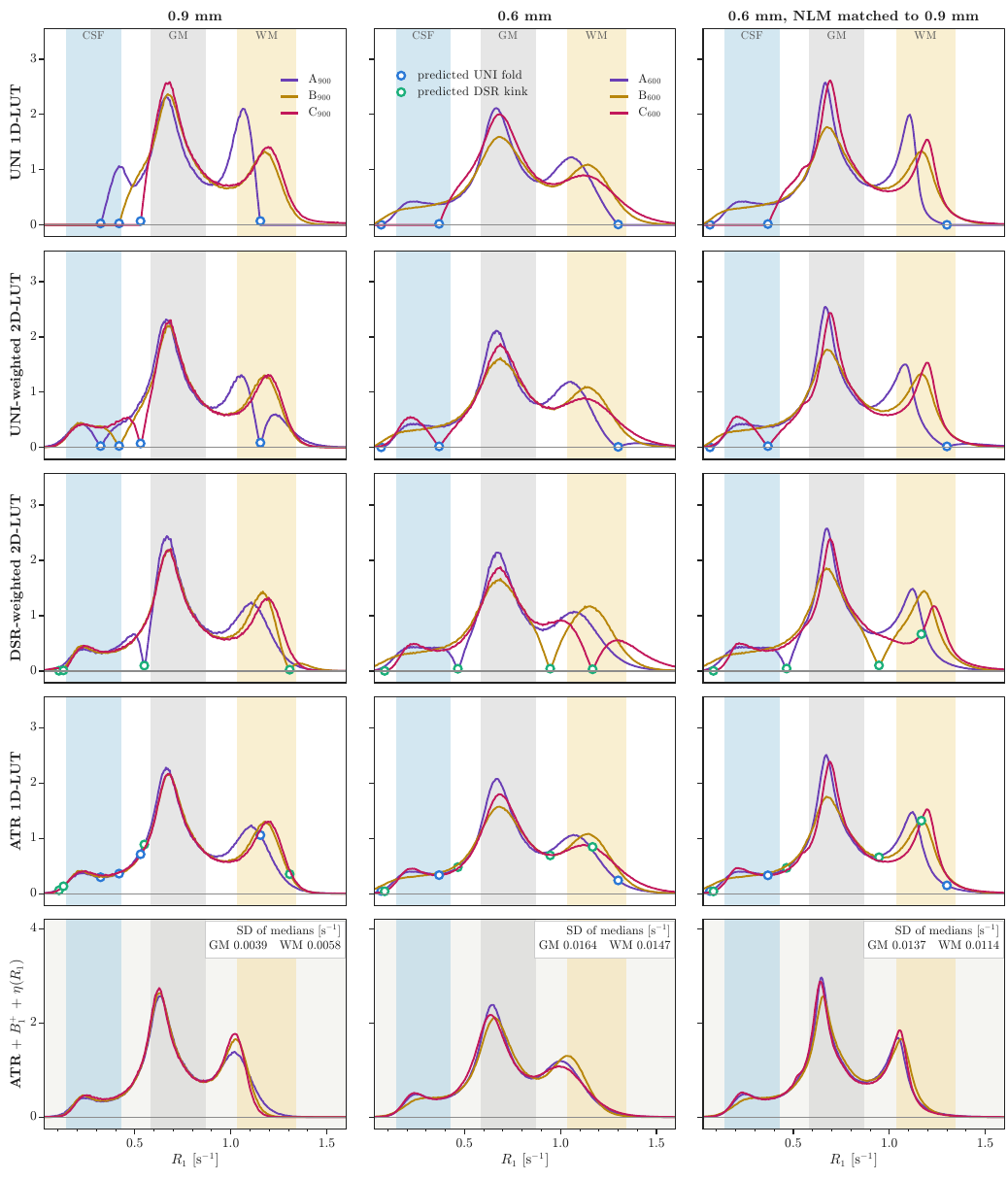}
\caption[R1 histograms, subject 1]{\legHistSone}
\label{fig:histS1}
\end{figure*}

\begin{figure*}[p]
\centering
\includegraphics[width=\textwidth]{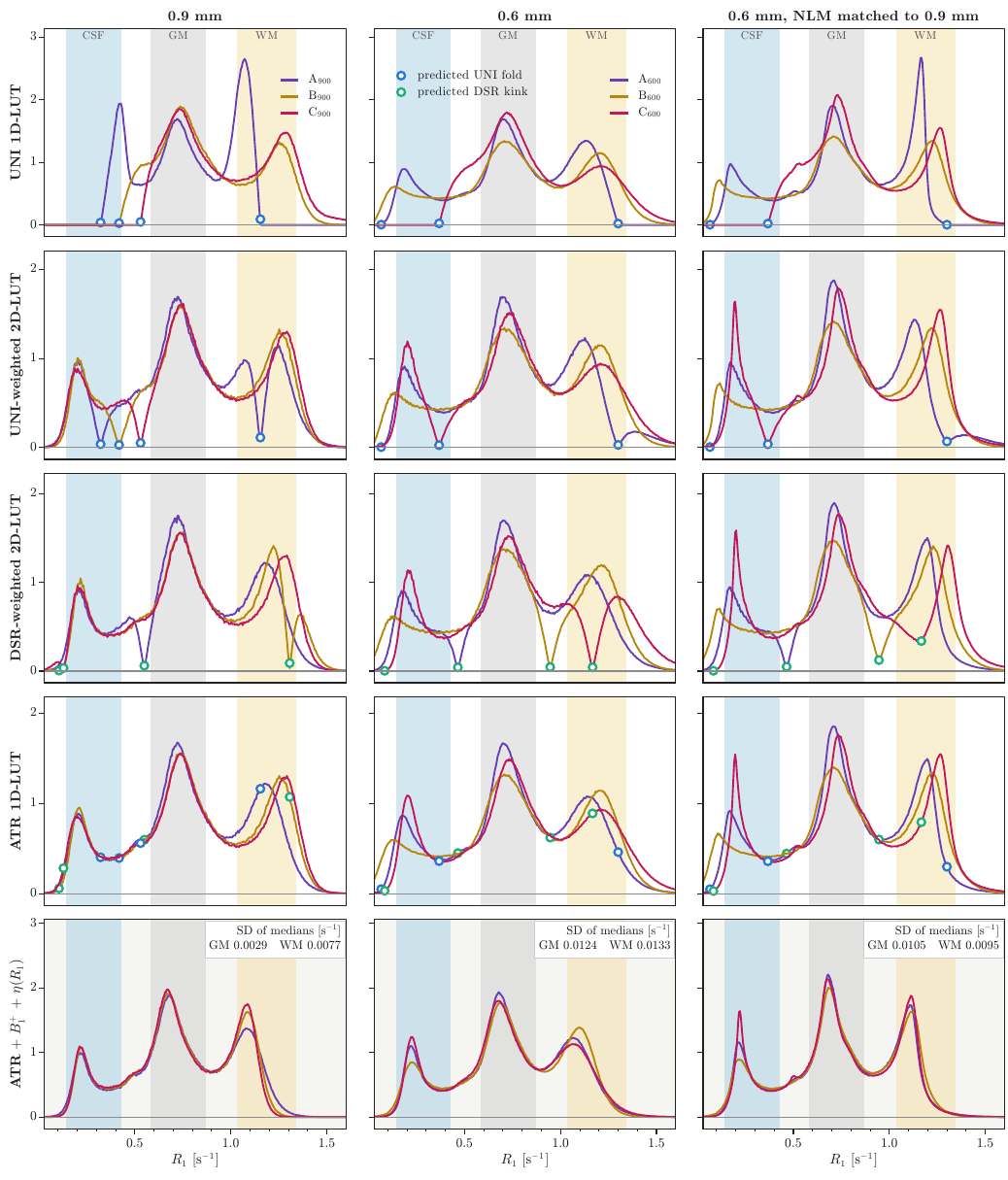}
\caption[R1 histograms, subject 3]{\legHistSthree}
\label{fig:histS3}
\end{figure*}

\end{document}